\documentclass[%
reprint,
amsmath,amssymb,
]{revtex4-2}
\usepackage[export]{adjustbox}
\usepackage{graphicx}
\usepackage{xcolor}
\usepackage{dcolumn}
\usepackage{bm}
\usepackage{amsmath}
\usepackage{hyperref}
\usepackage[normalem]{ulem}
\usepackage[mathlines]{lineno}

\begin{document}

\preprint{}

\title{Multi-scale Interactions between Tearing Instabilities and Ion-Scale Electron Temperature Gradient Driven Turbulence}
\author{T. Jitsuk$^{1,2}$, M.J. Pueschel$^{2,3,4}$, M.~Kong$^5$, O.~Sauter$^5$, E.~Poli$^6$, P.W. Terry$^{1}$, and M.~Muraglia$^7$\\\vspace{22pt}}
 \affiliation{ 
 $^1$Department of Physics, University of Wisconsin-Madison, Madison, WI 53706, United States of America
 \\
 $^2$Dutch Institute for Fundamental Energy Research, 5612~AJ Eindhoven, The Netherlands
 \\
 $^3$Eindhoven University of Technology, 5600~MB Eindhoven, The Netherlands
 \\
 $^4$Department of Physics and Astronomy, Ruhr-Universit\"{a}t Bochum, 44780 Bochum, Germany
 \\
 $^5$\'Ecole polytechnique f\'ed\'erale de Lausanne (EPFL), Swiss Plasma Center, CH-1015 Lausanne, Switzerland
 \\
 $^6$Max-Planck-Institut f\"ur Plasmaphysik, 85748 Garching, Germany
 \\
 $^7$Aix-Marseille Universit\'e, CNRS, PIIM UMR, 7345 Marseille, France
}

\date{\today}

\begin{abstract}
Multi-scale interactions between tearing instabilities and microturbulence in a TCV plasma are studied within the gyrokinetic framework. The tearing fluctuations appear in the vicinity of ion-scale electron-temperature-gradient-driven (ETG) modes, allowing mutual interactions to occur. Single-scale simulations that isolate tearing modes (TMs) or ETGs overestimate fluxes compared to those from multi-scale simulations. ETGs give rise to high electrostatic heat fluxes near the peak of the electron temperature gradient, while TMs can flatten the peak and reduce ETG fluxes. TM fluctuations additionally generate zonal flows, further suppressing the electrostatic flux. Single-scale TM simulation conversely exhibits significant electromagnetic heat fluxes due to neoclassical tearing modes (NTMs) driven by perturbed bootstrap current. Including ETG dynamics mitigates TM-induced corrugations, restoring the temperature profile close to equilibrium, thereby decreasing the NTM-driven fluxes. The findings show that multi-scale computations can be essential in capturing turbulence dynamics and anomalous transport in situations with (neoclassical) tearing activity.
\end{abstract}
\maketitle
\section{Introduction}
Magnetically confined plasmas are inherently subject to inhomogeneities that can drive instabilities and turbulence, triggering outward fluxes. This makes turbulence one of the main challenges in achieving a self-sustained burning plasma \cite{fasoli2023essay}. A comprehensive understanding of turbulent processes is necessary; it can enable effective turbulence control in fusion devices for improved confinement \cite{chapman2009improve,klinger2001chaos}. 

Most turbulence studies in confined plasmas have focused on dynamics at a single scale, i.e. that of the device-size or Larmor-radius-size fluctuations. By providing physical insight at moderate numerical cost, single-scale studies have enabled the development of turbulence prediction
tools, such as reduced \cite{staebler2007a}, integrated \cite{citrin2015real}, and surrogate models \cite{citrin2023fast,degrave2022magnetic}. 
However, turbulence is inherently multi-scale, involving a wide range of spatial and temporal scales and interactions among multiple types of instabilities; precise descriptions of turbulent processes need to account for their complex cross-scale interactions to enable more accurate approaches to predict and control plasma behavior.

Multi-scale interactions can involve MHD-scale fluctuations--e.g., toroidal Alfv\'en eigenmodes (TAEs), tearing modes (TMs) \cite{furth1963finite}, or neoclassical tearing modes (NTMs)--and ion-gyroradius-scale (ion-scale) instabilities \cite{ishizawa2019multi,muraglia2025multi}, including ion-temperature-gradient-driven (ITG) modes \cite{hu2014nonlinear,liu2016on}, trapped-electron modes (TEMs) \cite{williams2017turbulence,jitsuk2026turbulent}, and kinetic ballooning modes (KBMs) \cite{ishizawa2009thermal}. It can also occur between ion-scale and electron-gyroradius-scale (electron-scale) fluctuations such as electron-temperature-gradient-driven (ETG) modes \cite{pueschel2020multi,maeyama2017suppression,belli2025separability}. The most complex scenario arises when coupling spans the full range of the spectrum, from MHD scale to electron scale, and nonlinear computations simultaneously resolving these scales are at the present time only accessible in specific situations. 

Multi-scale studies reveal a variety of physical mechanisms. Fluctuations at one scale can modify the driving gradients, free-energy source, or accessibility mechanism of
fluctuations at another scale \cite{hu2014nonlinear,sen2009etg,mcdevitt2006multiscale}. Fluctuations at one scale can also  influence saturation mechanisms at another scale, such as their respective zonal flows (ZFs), which, for many types of instability-driven turbulence, serve as mediators that regulate energy transfer \cite{diamond2005zonal,ernst2009role,makwana2012role}. Such phenomena are limited or absent in single-scale studies, leaving a key gap in the understanding of turbulence. 

Of particular interest are interactions between MHD-scale TMs and ion-scale turbulence \cite{ishizawa2007multi,
poli2010gyrokinetics,
choi2021interaction}. When TMs are unstable, their nonlinear couplings alter magnetic topology through magnetic stochasticity, which can erode microturbulence-driven ZFs and consequently enhance transport. Reduction of TM activity allows ZFs to be more effectively sustained so that the energy transfer is well regulated and the confinement is improved \cite{carmody2015microturbulence, williams2017turbulence,williams2020impact, jitsuk2026turbulent,pueschel2020multi}. 
Under an insufficient micro-instability drive, unstable TMs can generate growing magnetic islands that excite small-scale drift-wave instabilities and magnetic stochasticity in the vicinity of the island separatrix \cite{hornsby2016the}. Conversely, microturbulence can enhance the negative viscosity that destabilizes TMs \cite{mcdevitt2006multiscale}. The TMs can furthermore generate \textbf{E}$\times$\textbf{B} flows that trigger magnetic reconnection, resulting in the formation of small-scale seed islands \cite{widmer2025is}, which can subsequently coalesce into larger islands and evolve nonlinearly into NTMs. Such NTMs are known to limit the achievable plasma $\beta$ and to precipitate major disruptions in tokamaks \cite{lahaye2006neoclassical,garcia2024stable,lahaye2022disruptive,kong2022physics}. While interactions of TMs and microturbulence have been studied to a moderate degree, comparatively little is known about NTM nonlinear interactions with microinstabilities or ZFs. 

In tokamak experiments, current-drive control is employed to stabilize TMs \cite{lahaye2006neoclassical,zohm2007control,kong2022physics,isayama2009neoclassical}. While such control techniques can suppress tearing activity, they can also enhance microturbulence \cite{cazabonne2023experimental}, as observed in gyrokinetic simulations; e.g., the excitation of electron-scale ETG during electron cyclotron heating \cite{skyllas2023on,skyllas2026submitted}. This opens the door for the microturbulence to directly interact with tearing instabilities in a similar fashion to processes in reversed-field pinches (RFPs), where core TMs are reduced by pulsed-poloidal current drive \cite{sarff1995transport} and microturbulence is thus able to emerge \cite{duff2018observation,thuecks2017evidence, ren2011experimental}, giving rise to instability-driven ZFs \cite{nishizawa2019direct} and a back reaction onto the TM remnants.

The incomplete understanding of the impacts of NTMs on microturbulence motivates the present investigation of multi-scale physics within a tokamak discharge. The aim is to capture multi-scale phenomena in numerical simulations and represent multi-scale interactions that may also be relevant in other tokamaks. In this study, a plasma discharge from the Tokamak \'a Configuration Variable
(TCV) is modeled. The discharge is heated by electron cyclotron power, and when the power is maximized, signatures of an NTM are found at the $q=m/n=2/1$ surface \cite{kong2020on}, where $q$ is the safety factor, while $m$ and $n$ are the poloidal and the toroidal wavenumbers, respectively. Simulations in this paper capture the existence of an NTM consistent with that observed in the experiment, by first identifying large-scale tearing instabilities in linear calculations at the location identified via experimental observation. Nonlinear calculations show that magnetic islands seeded by tearing instabilities are broadened and develop into NTMs. At higher toroidal wavenumbers $n\geq 4$, i.e., ion scales, ETGs dominate the spectrum despite the fact that ETGs are usually associated with electron scales. These modes nonlinearly give rise to strong electrostatic flux near the peaks of the normalized electron temperature gradient. When both MHD and ion scales are incorporated simultaneously in the same system, the total electron temperature profile is modified, leading to different transport levels than those obtained from single-scale calculations. This study captures the effects of the NTM on micro-scale modes, and vice versa.

In Section II, the simulation setup, including the computational tools, the details of the plasma discharge and equilibrium profiles, and corresponding plasma parameters employed in the simulations, is discussed. Section III presents a linear analysis of the fastest-growing instability at each wavenumber, providing a foundation for understanding the single-scale dynamics. Section IV discusses the nonlinear single-scale simulation results, with separate analyses of the nonlinear TM and ETG cases. Section V elaborates on the multi-scale interactions and the resulting simulation outcomes. Section VI provides overall perspective and concluding remarks.

\section{Numerical setup}
To account for the effects of MHD-type instabilities on microturbulence dynamics, the global version \cite{gorler2011the} of the gyrokinetic code \textsc{Gene} \cite{jenko2000electron} is employed. The code solves the Vlasov-Maxwell system equations in 5D phase space \cite{brizard2000variational} using a $\delta f$ approach, i.e., the total distribution $F$ is decomposed into a background $F_0$ and the perturbed distribution $\delta f$. Unlike the local version \cite{merz2008gyrokinetic}, where the equilibrium profiles and gradients are set to constant values across the small radial flux-tube domain--suitable for studying localized instabilities and turbulence \cite{pueschel2020multi}, the global code incorporates radially-varying equilibrium profiles that are consistent with experiments to study large-scale instabilities which cover a substantial portion of the domain \cite{di2025understanding}. Note that the gyrokinetic framework is not adapted to account for the fact that at system size ($n = 1$), parallel derivatives can be on the same order as perpendicular derivatives. Future investigations with an improved (gyro-)kinetic framework will be required to determine whether this shortcoming of the approach is likely to introduce sizable errors. Various Maxwellian background distributions have been implemented to study specific plasma instabilities \cite{di2018non}, including a shifted Maxwellian (SM) distribution function 
\begin{equation}
F_\mathrm{SM}=\dfrac{n_0m^{3/2}}{(2\pi T_0)^{3/2}}\exp\left[-\dfrac{(v_\parallel-v_{\parallel0})^2}{2T_0/m}-\dfrac{\mu B_0}{T_0}\right],
\end{equation}
enabling the computation of current-gradient driven instabilities \cite{jitsuk2024global}. Here, $n_0$, $T_0$, $B_0$ and $v_{\parallel0}$ are the radially-dependent equilibrium density, temperature, magnetic field, and shift in parallel velocity $v_\parallel$, respectively. The magnetic moment is denoted by $\mu$, and $m$ is the particle mass. The radial derivative of the shifted Maxwellian results in a current-density gradient in addition to the pressure gradients obtained from the conventional Maxwellian distribution, namely
\begin{equation}
\begin{aligned}
    \nabla F_{\mathrm{SM}} 
    =\bigg\{\dfrac{\nabla T_0}{T_0}\left[\dfrac{3}{2}-\dfrac{(v_\parallel-v_{\parallel0})^2}{2T_{0}/m}-\dfrac{\mu B_0}{T_0}\right]-\dfrac{\nabla n_0}{n_0}\\
    +\dfrac{2(v_\parallel-v_{\parallel0})\nabla v_{\parallel0}}{2T_{0}/m}-\dfrac{\mu\nabla B_0}{T_0}\bigg\}F_{\mathrm{SM}}.
\end{aligned}
\end{equation}
The pressure gradients $\nabla T_0$ and $\nabla n_0$ give rise to drift-wave instabilities, while the gradient of the shifted parallel velocity $\nabla v_{\parallel0}$, representing the parallel current-density gradient $\nabla J_\parallel$, drives TMs. Simulations labeled \textit{all gradients} account for temperature, density, and current-density gradients. The shifted Maxwellian--and hence, the shifted velocity--is also incorporated into the coupled Poisson-Ampere equations \cite{jitsuk2024global}, allowing the self-consistent computation of TM-microturbulence dynamics. 

\begin{figure}
\centering
\includegraphics[scale=0.49]{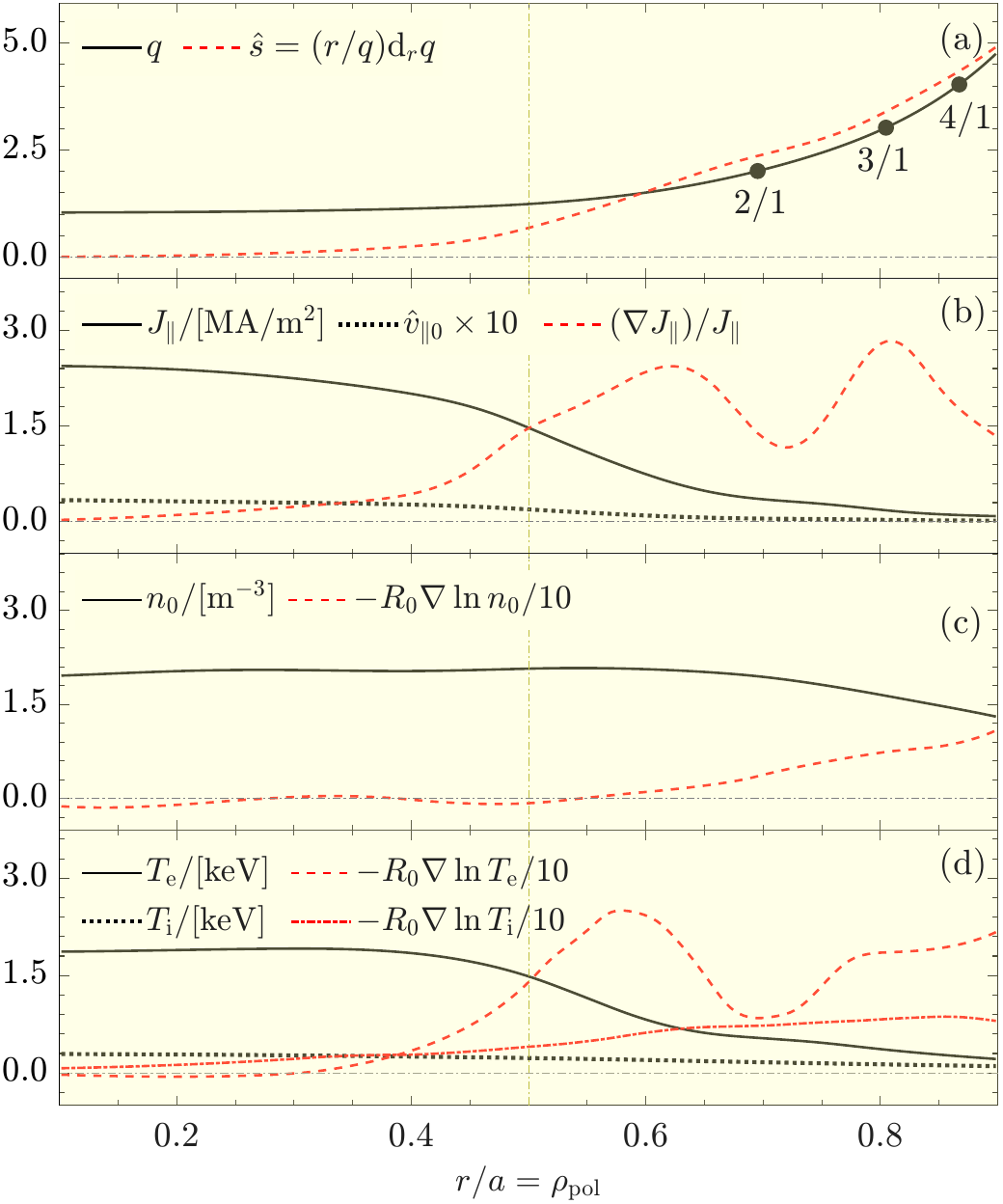} 
\caption{\label{fig:profiles} Equilibrium profiles of TCV discharge 59151. From top to bottom, the safety factor, parallel current, density, and temperatures are shown, in addition to their respective normalized gradients. The simulation domain covers $0.1<r/a<0.9$ with the center at $r/a=0.5$.}
\end{figure}

This study focuses on multi-scale interactions in the TCV discharge 59151, at experimental time $t=1.73$\,s (see Fig.~2 of Ref.~\cite{kong2020on}). In this discharge, co-plasma-current electron cyclotron current drive (co-ECCD) was deposited around the magnetic axis, and a 2/1 (N)TM was triggered once the co-ECCD power reached a sufficient level. The numerical equilibrium profile input for \textsc{Gene}, including the magnetic geometry, is reconstructed from the experimental data using the equilibrium reconstruction code CHEASE \cite{lutjens1996the}. The plasma safety factor $q$ together with the corresponding magnetic shear $\hat{s}=(r/q)\mathrm{d}_rq$ are displayed in Fig.~\ref{fig:profiles}(a), revealing low-order rational surfaces at the outer radii. The $q$ profile was minimally modified by raising its on-axis value from 0.91 to 1.04 to avoid possible interactions from 1/1 instabilities and to focus better on TMs. The original profile is kept from $r=0.25$ onwards to avoid affecting TMs in outer rational surfaces. Some intermediate-order resonant surfaces, including $q=4/3,\,3/2$, and others, can also be identified closer to the magnetic axis. The parallel current density profile used for the calculation of $v_{\parallel0}$ is shown in Fig.~\ref{fig:profiles}(b). A strong normalized current gradient $\nabla J_\parallel/J_\parallel$ is observed in the region of the low-order rational surfaces. The ion and electron density profiles, as in Fig.~\ref{fig:profiles}(c), are set to be equal, $n_\mathrm{0i}=n_\mathrm{0e}$, along with their corresponding gradients $\omega_{n\mathrm{i}}=\omega_{n\mathrm{e}}=\omega_{n}=-R_0\mathrm{d}_r\ln n_0$, consistent with the quasineutrality condition. Figure~\ref{fig:profiles}(d) shows that the electron temperature gradient $\omega_{T\mathrm{e}}=-R_0\mathrm{d}_r\ln T_\mathrm{0e}$ and current density gradient exhibit a similar spatial structure, with both gradients flattening inside the $q=2/1$ surface and peaking on either side. This behavior is associated with the excitation of the 2/1 island due to tearing, which flattens the electron temperature profile, then providing the drive for the NTM, consistent with experimental observations, compare Fig.~1(b). The spatial correspondence between these profiles suggests that drift-wave and tearing-type instabilities may be unstable in the same region, thereby facilitating multi-scale interactions. Although using the equilibrium reconstructed at this specific experimental time slice allows the simulations to more closely reproduce the experimentally observed plasma conditions, the temperature and current density profiles already reflect the influence of the 2/1 magnetic island. Consequently, both the linear stability of the tearing mode and the subsequent nonlinear evolution of the NTM predicted by these simulations may differ from those of the plasma prior to the island onset.

The simulation input plasma parameters are derived from reference quantities of the equilibrium profiles. The reference mass $m_\mathrm{ref}$, magnetic field $B_\mathrm{ref}$, temperature $T_\mathrm{ref}$, density $n_\mathrm{ref}$, and length $L_\mathrm{ref}$ are set to the deuterium mass $m_\mathrm{D}$, the on-axis magnetic field $B_0(r/a=0)$, the mid-radius electron temperature $T_\mathrm{e0}(r/a=0.5)$, the mid-radius density $n_0(r/a=0.5)$, and the major radius $R_0$, respectively. Here, the normalized radial domain is spanned by $r/a=\rho_\mathrm{pol}=\sqrt{\psi/\psi_\mathrm{edge}}$, where the poloidal flux $\psi$ is normalized to its edge value $\psi_\mathrm{edge}$, giving a range spanning $r/a\in[0.1,0.9]$. The electron plasma beta is $\beta_\mathrm{e} = 8\pi n_\mathrm{ref}T_\mathrm{ref}/B_\mathrm{ref}^2 = 0.0061$. The normalized acoustic Larmor radius is $\rho^* = \rho_\mathrm{ref}/a = [c/(eB_0)]\sqrt{T_\mathrm{ref}m_\mathrm{ref}} = 0.014$, where $c$ is the speed of light, and $e$ is the unit charge. The TCV inverse aspect ratio $a/R_0 = 0.317$, with the minor radius $a$, and the experimental deuterium mass ratio $m_\mathrm{e}/m_\mathrm{D} = 2.724\times10^{-4}$ are used. The normalized electron–ion collision frequency, in units of $c_\mathrm{s}/R_0$, is $\nu_\mathrm{ei} = 4\sqrt{m_\mathrm{D}/m_\mathrm{e}}(\pi\ln\Lambda)e^4 n_\mathrm{ref}L_\mathrm{ref}/(2^{3/2}T_\mathrm{ref}^2) = 0.0735$, where the Coulomb logarithm $\ln \Lambda = 24 - \ln\left[\sqrt{10^{13}n_\mathrm{ref}}/(10^3T_\mathrm{ref})\right]$, and the reference speed $c_\mathrm{ref}=\sqrt{T_\mathrm{ref}/m_\mathrm{ref}}=\sqrt{T_\mathrm{e0}/m_\mathrm{D}}\equiv c_\mathrm{s}$.

Resolution requirements for linear simulations vary substantially throughout the studies presented here and were determined for each parameter scan individually. The set of maximum resolutions over the entire set of simulations for the radial and parallel directions, parallel velocity, and perpendicular velocity in terms of the magnetic moment are $N_x=1024$, $N_z=32$, $N_{v_\parallel}=128$, and $N_\mu=32$, respectively, with the parallel and perpendicular velocity domains $L_{v_\parallel}=3$ and $L_\mu=16$, respectively. In contrast, all nonlinear simulations use identical resolutions, except for the number of toroidal mode harmonics.  The resolutions are $N_x = 512$, $N_z = 32$, $N_{v_\parallel} = 32$, and $N_\mu = 24$, with $L_{v_\parallel}=3$ and $L_\mu=12$. These resolutions have been checked to be converged at least in the ETG system of 32 toroidal Fourier modes. Dirichlet boundary conditions with a Krook damping operator \cite{gorler2011the} are applied in buffer zones, occupying 10\% of the simulation domain at each boundary, with rates 2 $c_s/R_0$. Heat and particle sources with rates 0.5\,$c_\mathrm{s}/R_0$ are imposed in the simulation domain to prevent large deviations of fluctuating quantities from equilibrium, thereby maintaining the validity of the $\delta f$ approximation. These sources are selected such that only minimal and local variations of equilibrium profiles are allowed. Hyperdiffusivities \cite{pueschel2010hyperdiffusivity} applied to the $x$, $z$, and $v_\parallel$ discretizations are $D_x=5$, $D_z=100$, and $D_{v_\parallel}=2$, respectively. 

\section{Linear Analysis\label{section:linear analysis}}

\begin{figure}
\centering
\includegraphics[scale=0.48]{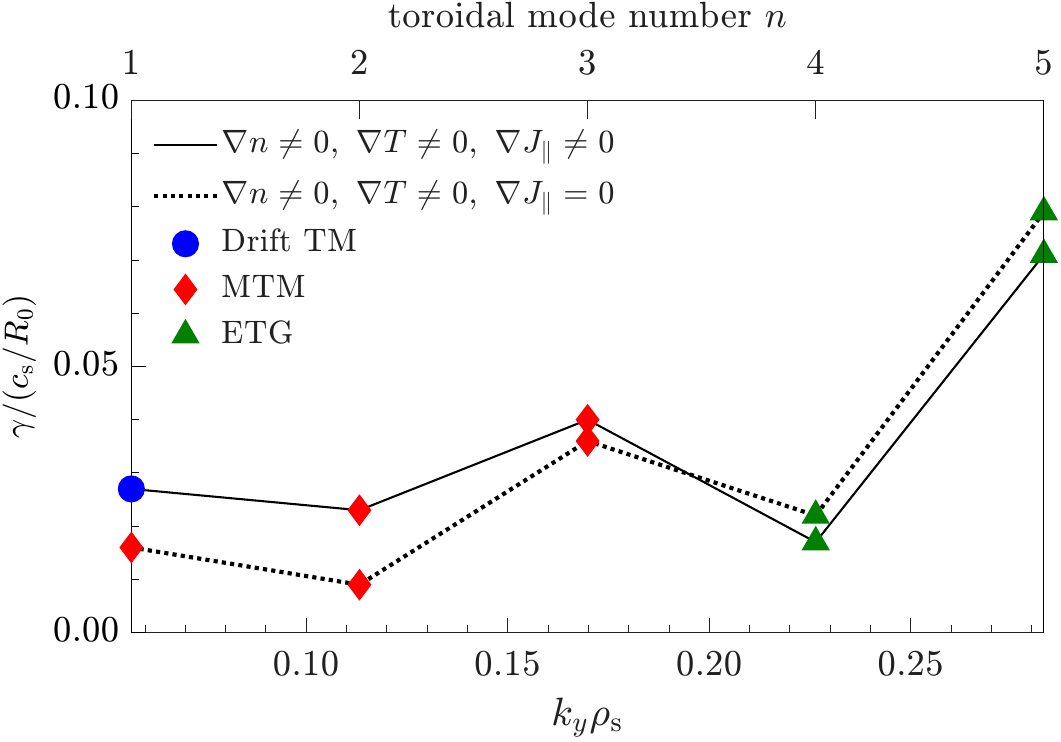} 
\caption{\label{figure:linear_spectrum_low_n}Linear growth-rate spectra at low $k_y$, showing different instabilities. The solid and dotted lines represent simulations with and without current density gradient $J_\parallel$, respectively. With \textit{all gradients} (compare the legend), a drift-tearing mode (drift-TM, blue circle) is identified at $n=1$, while microtearing modes (MTMs, red diamonds) are found at $n=2$ and $n=3$; ion-scale electron-temperature-gradient-driven modes (ETGs, green triangles) appear at $n\geq4$.}
\end{figure}

\begin{figure}
\includegraphics[scale=0.44]{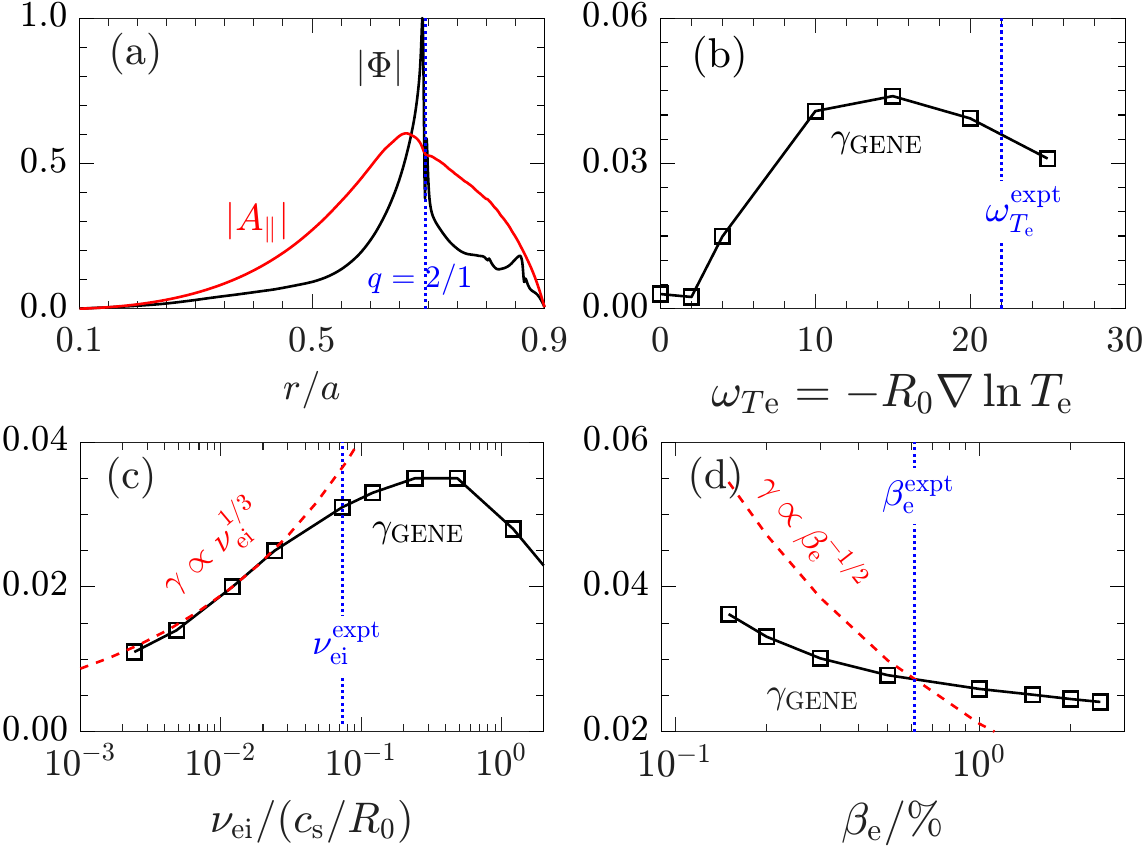} 
\caption{\label{n01_DTM} Eigenmode characteristics at $n=1$: (a) radial profiles of the electrostatic potential $\Phi$ and the parallel vector potential $A_\parallel$, normalized by maximum $|\Phi|$, with discontinuities at the $q=2/1$ surface. Under variation of plasma parameters, the TM growth rates $\gamma_\mathrm{GENE}$ obtained from simulation as a function of (b) electron temperature gradient $\omega_{T\mathrm{e}}$, (c) ion-electron collision frequency $\nu_\mathrm{ei}$, and (d) the normalized plasma pressure $\beta$ signify a drift-TM. The blue dotted lines in (b)-(d) represent plasma parameters derived from the experimental equilibrium.}
\end{figure}

A growth-rate spectrum of dominant instabilities as a function of the binormal wave number $k_y$, i.e., scanning the toroidal mode number $n$, is shown in Fig.~\ref{figure:linear_spectrum_low_n}. Note that $k_y=nq(r_0)/r_0$ in units of $\rho_\mathrm{s}^{-1}$, where $r_0$ is the center of the simulation domain, the mid-radius in this case, and $\rho_\mathrm{s}$ is the sound gyroradius. For the TCV experimental equilibrium with all gradients included, three instabilities are driven at different wavenumbers. At $n=1$, a mode is observed for which the radial eigen-mode structures of the electrostatic potential $\Phi$ and the parallel vector potential $A_\parallel$ extend across the entire radial domain and exhibit discontinuities at the $q=2/1$ surface as shown in Fig.~\ref{n01_DTM}(a), corresponding to TM characteristics. The tearing stability parameter $\Delta^\prime$, which is proportional to the TM growth rate \cite{furth1963finite}, is calculated from the jump in the radial derivative of $A_\parallel$ across the singular layer $r_\mathrm{s}$,
\begin{equation}
a\Delta^\prime=\dfrac{1}{|A_\parallel|}\dfrac{\mathrm{d}|A_\parallel|}{\mathrm{d}r}\bigg|_{r_\mathrm{s}^-}^{r_\mathrm{s}^+}, 
\end{equation}
where $r_\mathrm{s}^\pm$ are the upper and the lower bounds of the singular layer, respectively. In this case, $a\Delta^\prime=6.4$, confirming that the $n=1$ mode is an unstable TM. 

Pressure gradients, particularly the electron temperature gradient $\omega_{T\mathrm{e}}$, influence TM stability. Fig.~\ref{n01_DTM}(b) shows the TM growth rate as a function of $\omega_{T\mathrm{e}}$, which, to assess mode response, is modeled to be radially constant, i.e., replacing the experimental profile by the analytic hyperbolic tangent profile. At the value of the experimental gradient $\omega_{T\mathrm{e}}\approx 22$, the growth rate is significantly larger than that in the no-gradient case; however, with increasing normalized gradient, the growth rate decreases due to diamagnetic stabilization \cite{drake1977kinetic}. The electron temperature gradient also induces mode rotation (not shown), giving the $n=1$ mode a rotational frequency $\omega = -0.164\,c_\mathrm{s}/R_0$. A negative frequency signifies that the TM is rotating in the electron diamagnetic direction with the frequency $f=\omega/(2\pi) = 8\,$kHz, consistent with experimental measurement that exhibits the TM frequency of 5\,kHz. As mode dynamics and stability are dominantly influenced by $\omega_{T\mathrm{e}}$, this TM is classified as a drift-TM.

The growth rate as a function of collision frequency $\nu_\mathrm{ei}$ in Fig.~\ref{n01_DTM}(c) shows that the drift-TM closely follows the scaling $\gamma\propto\nu^{1/3}$ at low collisionality, consistent with the semi-collisional TM \cite{drake1977kinetic,porcelli1991collisionless,jitsuk2024global}. At higher collisionality $\nu_\mathrm{ei}\sim0.5$, the mode drive becomes increasingly less efficacious, attributable to mode broadening and collisional damping \cite{chen2026benchmark,hornsby2015the}.

A scan over the normalized plasma pressure $\beta_\mathrm{e}$, in Fig~\ref{n01_DTM}(d), shows that the growth rate does not follow the scaling $\gamma_\mathrm{TM} \propto \beta_\mathrm{e}^{-1/2}$ as in classical TM theory \cite{jitsuk2024global}, but instead exhibits a shallower scaling due to the presence of the pressure gradients. When the gradients are removed (not shown), and the consistent TM scaling as in Ref.~\cite{jitsuk2024global} is recovered. The drift-TM scaling contrasts with microtearing mode (MTM) in that while the MTM growth rate increases with $\beta_\mathrm{e}$, the drift-TM growth rate decreases with $\beta_\mathrm{e}$.

\begin{figure}
\includegraphics[scale=0.34]{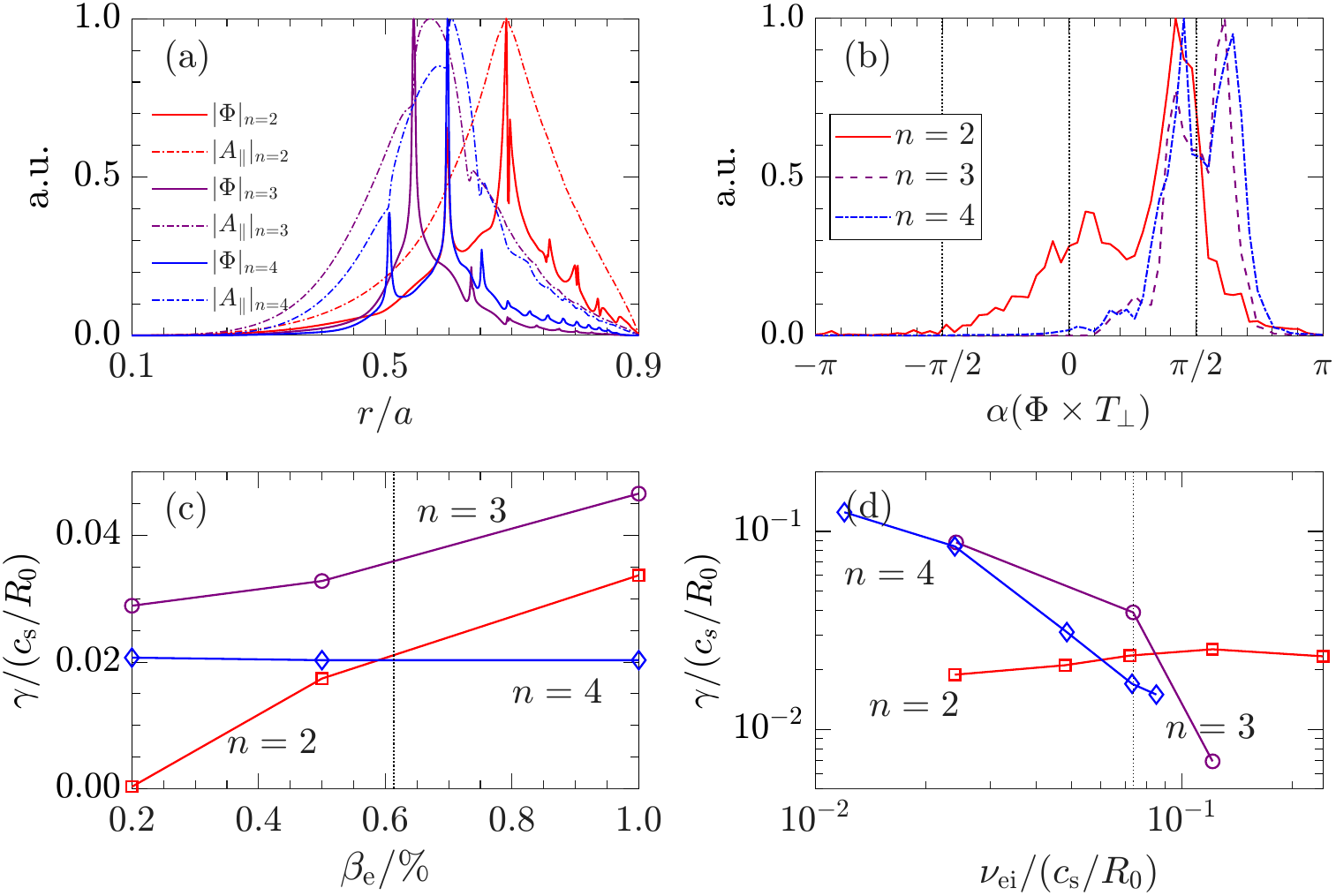} 
\caption{\label{n02to4}Characteristics of the $n=2-4$ modes: (a) radial profiles of electrostatic potential $\Phi$ and parallel vector potential $A_\parallel$, (b) cross phases between $\Phi$ and perpendicular electron temperature fluctuation $T_{\mathrm{e}\perp}$, as well as mode response to the (c) normalized electron pressure $\beta_\mathrm{e}$, and (d) electron-ion collision frequency $\nu_\mathrm{ei}$. These show that $n=2-3$ are MTMs, while $n=4$ is an ETG. The vertical dotted lines in panel (c) and (d) represent the experimental values of $\beta_\mathrm{e}$ and $\nu_\mathrm{ei}$, respectively.} 
\end{figure}

For wavenumbers $n=2$ and $n=3$, the modes are identified as MTMs, whereas modes with $n\geq4$ correspond to ion-scale ETG. As shown in Fig.~\ref{n02to4}(a), modes with $n=2,\,3$ exhibit radial structures similar to the $n=1$ case, specifically, the electrostatic potential $\Phi$ peaks at low-order rational surfaces, and the parallel vector potential $A_\parallel$ shows discontinuities at these locations. However, these modes yield $\Delta'<0$, while the current density can enhance them, as shown in Fig.~\ref{figure:linear_spectrum_low_n} when comparing the case with and without current density $\nabla J_\parallel$. In contrast, the $n\geq 4$ modes are slightly stabilized by the current density. 

The $n=2-4$ modes are predominantly driven by electron temperature gradients, as evidenced by the cross-phase analysis shown in Fig.~\ref{n02to4}(b). The cross phase between $\Phi$ and the perpendicular electron temperature fluctuation $T_{\rm{e}\perp}$ is approximately $\pi/2$, indicating the electron temperature gradient is the instability driving force. The results from the cross-phase analysis agree with the mode frequencies, showing that all modes propagate in the electron diamagnetic direction. To differentiate the modes from TEMs, additional analysis separating trapped electrons is performed, and the results reveal that trapped electrons exert little influence on mode stability, allowing exclusion of TEMs. 

For $n=2$ and $n=3$, the electron pressure $\beta_\mathrm{e}$ exhibits a destabilizing effect, with growth rates increasing as $\beta_\mathrm{e}$ rises, as shown in Fig.~\ref{n02to4}(c). This behavior contrasts with the $n=1$ case, where the mode is stabilized at higher $\beta_\mathrm{e}$. The $n = 2$ mode also exhibits a threshold in $\beta_\mathrm{e}$, consistent with MTM literature \cite{doerk2011gyrokinetic}. In contrast, the $n=3$ mode does not show a clear threshold, but its growth rate still increases monotonically with $\beta_\mathrm{e}$, indicating stronger drive at higher $\beta_\mathrm{e}$ as expected for MTMs. Unlike the former two modes, the $n=4$ mode exhibits a slight reduction in growth rate at higher $\beta_\mathrm{e}$. This trend persists for modes with higher $n$, suggesting a different underlying instability mechanism compared to the lower-$n$ MTMs. With this difference in $\beta_\mathrm{e}$ response, the $n=4$ is identified as an ETG mode.

The collisionality scan in Fig.~\ref{n02to4}(d) further supports this classification. For $n=2$, the growth rate increases gradually with electron–ion collision frequency $\nu_\mathrm{ei}$, followed by stabilization at higher $\nu_\mathrm{ei}$, a behavior characteristic of MTMs \cite{xie2023ballooning,predebon2013on}. In contrast, the $n=3$ mode is monotonically stabilized as collisionality increases. The MTM identified at $n=3$ possibly already resides in a relatively high-collisionality regime, where further increases in $\nu_\mathrm{ei}$ lead to damping \cite{doerk2012gyrokinetic}. Attempts to obtain the scaling at lower collision frequency were unsuccessful due to a mode transition to a different MTM branch. The $n=4$ mode is likewise stabilized with increasing collisionality. This, combined with the preceding analyses, confirms that $n=4$ exhibits an ion-scale ETG mode.

Consistent with the preceding identification, the $n=4$ ETG mode is predominantly electrostatic, with $|\Phi^{n=4}|/|A_\parallel^{n=4}|\approx15$, and exhibits ballooning parity, characterized by even $\Phi$ and odd $A_\parallel$ along the parallel $z$ direction (not shown). The ratio $|\Phi|/|A_\parallel|$ further increases with $n$. As expected given scale separation, the growth rate at $n=4$ ($k_y=0.23$) is approximately three orders of magnitude smaller than the maximum electron-scale ETG growth rate ($0.025$ compared to $27\,c_s/R_0$) at $n=680$ ($k_y=30$). Qualitatively, the mode is reproduced when simulating at ion-scale $k_y$ with adiabatic ions, confirming its identification as ETG. The existence of such ion-scale ETG modes is consistent with previous findings by Ref.~\cite{parisi2020toroidal} and with extrapolation of the ETG spectrum reported by Ref.~\cite{pueschel2020multi}, from which it can be inferred that there, an ion-scale ETG mode is unstable down to $n=4$.

Extending this observation to modes with $n>4$ consistently yields the same qualitative behavior as the $n=4$ mode. In particular, these modes are electrostatic, showing growth-rate stabilization with respect to $\beta_\mathrm{e}$, monotonic stabilization with increasing collisionality $\nu_\mathrm{ei}$, and cross-phase characteristics indicative of electron-temperature-gradient drive. Their mode frequencies remain in the electron diamagnetic direction and increase in magnitude with $n$, while maintaining drift-wave features. These consistent trends continue to higher mode numbers $n\sim 1400$, corresponding to $k_y\sim61$, supporting the low-$n$ modes of this branch to be identified as ion-scale ETG modes.

The linear analysis can be summarized as: the $n=1$ mode corresponds to a drift-TM, while the $n=2-3$ modes are identified as MTMs, subsequently termed low-$k_y$ MTMs in this paper. Since the $n=1-3$ modes are tearing-type instabilities, here they sometimes are collectively referred to as ``tearing instabilities.'' Modes with $n\geq4$ are identified as (ion-scale) ETGs. Note that there appear to be subdominant MTMs at the same wavenumber range as ion-scale ETGs, where these subdominant MTMs are different from the low-$k_y$ MTMs. Next, the expression of these instabilities in single-scale turbulence simulations is investigated.

\section{Single-scale turbulence characteristics}
\subsection{Nonlinear system of drift-TM and low-$k_y$ MTM}

Tearing instabilities are incorporated in a nonlinear simulation, referred to as the ``tearing-only'' system, to elucidate their role in the multi-scale tearing–microturbulence interaction. The system here consists of the $n=1$ drift-TM and the $n=2,3$ MTMs, along with the $n=0$ zonal mode, performed with all background gradients included. Since tearing instabilities are electromagnetic modes, their nonlinear dynamics give rise to a predominant electromagnetic (em) electron heat flux $Q_\mathrm{e}^\mathrm{em}$ \cite{jitsuk2024global}. The evolution of the tearing-only system can therefore be characterized through the evolution of the electromagnetic heat flux. The total heat flux is defined \cite{disiena2019implementation} as
\begin{equation} 
Q_s(\textbf{x}) = \dfrac{1}{2}\int m_sv^2v_E(\textbf{x})f_{1s}(\textbf{x},\textbf{v})\mathrm{d}^3\textbf{v},\label{eq:heat_fluex} 
\end{equation}
where $m_s$ denotes the species $s$ mass, $\textbf{v}$ is the particle velocity with magnitude $v$, and $v_E$ is the magnitude of the $\mathbf{E}\times\mathbf{B}$ drift velocity, given by $v_E=-(c/B_0)\partial_y[\Phi-(v_\parallel/c)A_\parallel]$. The electrostatic heat flux arises from the scalar potential $\Phi$, and the electromagnetic contribution is associated with the vector potential $A_\parallel$. In the presence of a finite $v_{\parallel0}$, the two potential components couple through the field equations \cite{jitsuk2024global}.

\begin{figure}
\includegraphics[scale=0.445,trim={0 0 0 0.65cm},clip]{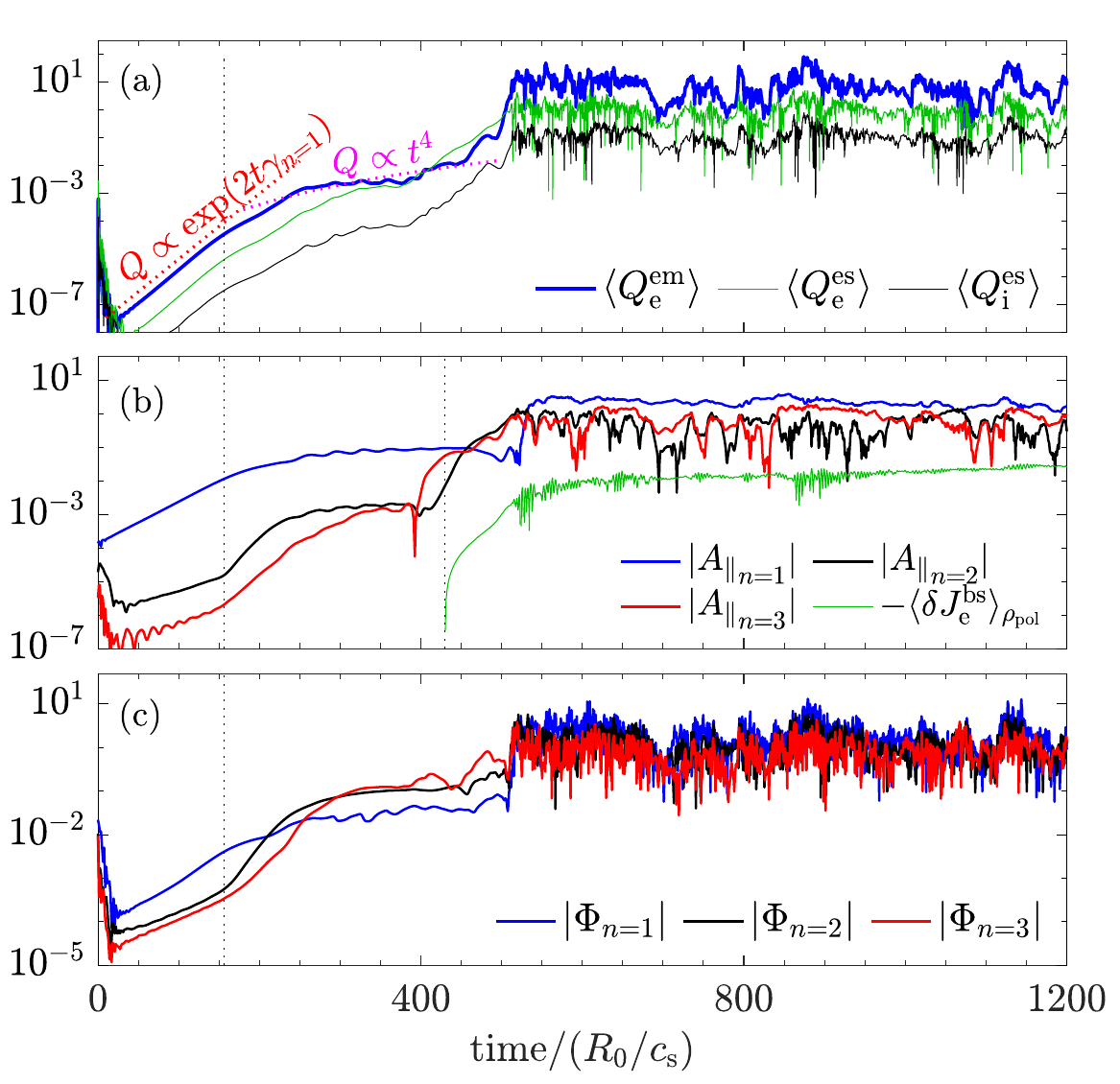} 
\caption{\label{fig:teaing-only_fluxes} Time history of (a) ensemble-averaged heat fluxes $\langle Q\rangle$ in gyro-Bohm units $Q_\mathrm{GB}=c_\mathrm{s}\rho_\mathrm{s}^2n_0T_\mathrm{e0}/R_0^2$, (b) amplitudes of parallel vector potential $|A_\parallel|$, and (c) amplitudes of scalar potential $|\Phi|$ in the tearing-only system. The volume-averaged perturbed bootstrap current $\langle J_\mathrm{e}\rangle_\mathrm{bs}$ in MA/m$^2$ is also shown in (b). Three phases are observed: a linear phase dominated by $n=1$ drift-TM at $t\lesssim200$, a nonlinear island broadening phase with coupling of $n=1-3$ modes at $200\lesssim t\lesssim 400$, and a quasi-stationary phase at $t\gtrsim500$.}
\end{figure}
\begin{figure}
\includegraphics[scale=0.435]{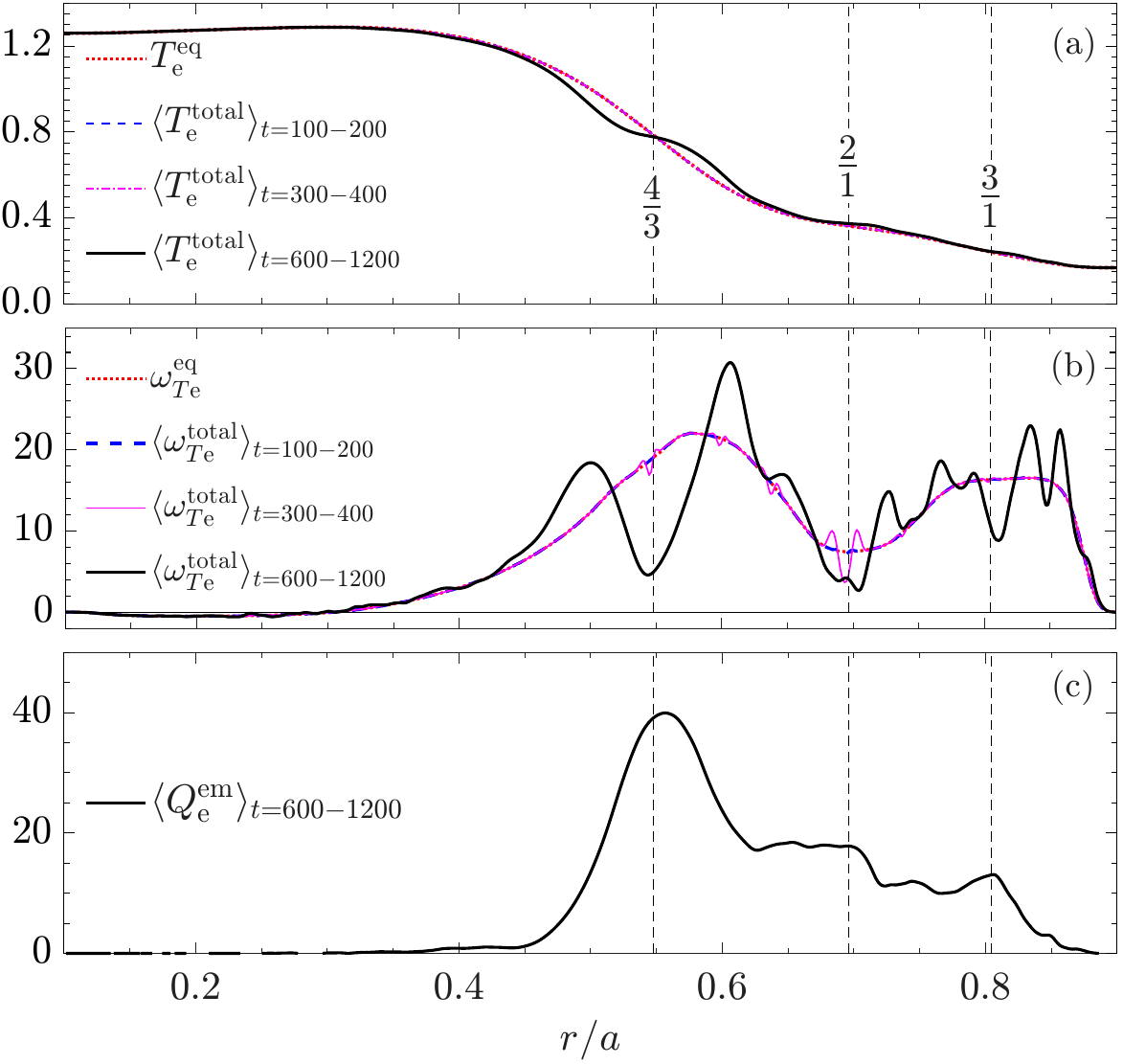} 
\caption{\label{fig:flatten_profiles_tm} Radial profiles of time-averaged electron temperature (a) and its normalized gradients (b) for different time slices, compare the time history in Fig.~\ref{fig:teaing-only_fluxes}. The electromagnetic electron heat flux in gyro-Bohm units $Q_\mathrm{GB}=c_\mathrm{s}\rho_\mathrm{s}^2n_0T_\mathrm{e0}/R_0^2$ (c) from the nonlinear tearing-only system shows strong flux driven at the flattened regions, demonstrating how corrugated profiles affect NTMs.}
\end{figure}

As shown in Fig.~\ref{fig:teaing-only_fluxes}(a), the volume-averaged electromagnetic electron heat flux $\langle Q_\mathrm{e}^\mathrm{em} \rangle$ dominates over the other flux components. For $t\lesssim 200$, $\langle Q_\mathrm{e}^\mathrm{em} \rangle \propto \exp(2t\gamma_{n=1})$, indicating a linear phase governed by the growth of $n=1$ mode. Nonlinear coupling during this phase is weak, as the amplitudes of $A_\parallel$ in panel (b) and $\Phi$ in panel (c) for the $n=2$ and $n=3$ modes are significantly smaller than those of $n=1$. 

As the modes in the system grow, the corresponding magnetic islands with the width \cite{zarzoso2015verification,navarro2017effect}  $w=\sqrt{8R_0 q_\mathrm{s} |A_{\parallel}^\mathrm{un}|/(B_0 \hat{s})}$ broaden. Note that with \textsc{Gene} normalization $w\approx4.7\sqrt{|A_\parallel|}\rho_\mathrm{i}$, where $|A_\parallel|$ is the normalized vector potential corresponding to the unnormalized $|A_\parallel^\mathrm{un}|$. At $t\approx 200$, the width of the $n=1$ island is comparable to the electron skin depth $\delta_\mathrm{e}=\sqrt{(m_\mathrm{e}/m_\mathrm{i})(T_\mathrm{e}/T_\mathrm{i})}(\rho_\mathrm{i}/\sqrt{\beta_\mathrm{e}/2})\sim \rho_\mathrm{i}$, which serves as a proxy for the singular layer width in the semi-collisional tearing regime \cite{drake1977kinetic, rutherford1973nonlinear, hornsby2016the, jitsuk2024global, porcelli1991collisionless}.  The island with $n=1$ then transitions from linearly growing with an exponential scaling to nonlinear growth with an algebraic scaling $|A_{\parallel,n=1}| \propto t^2$, consistent with the nonlinear tearing evolution described by the Rutherford model \cite{rutherford1973nonlinear}. The $n=1$ mode remains the dominant contribution to the electromagnetic heat flux, which in this phase increases as $\langle Q_\mathrm{e}^\mathrm{em}\rangle\propto t^4$, consistent with the mode amplitude. The electrostatic potentials $|\Phi_{n=2}|$ and $|\Phi_{n=3}|$ increase, and nonlinear coupling is gradually enhanced, leading to corresponding growth in $|A_{\parallel,n=2}|$ and $|A_{\parallel,n=3}|$. The latter two remain relatively small compared to $|A_{\parallel,n=1}|$, and their coupling with the $n=1$ mode results in only weakly oscillatory behavior in the heat flux observed during this time. Local flattening of equilibrium profiles by nonlinear TMs is minimal in this phase, shown in Fig.~\ref{fig:flatten_profiles_tm}, as the widths of the nonlinear islands are still insignificant. Only a small amount of perturbed bootstrap current is therefore induced, providing only a minimal enhancement on the island growth; hence the transport is not significantly altered.

At $t\gtrsim430$, all tearing harmonics reach significant amplitudes, and the corresponding magnetic islands grow such that $w \gtrsim \rho_\mathrm{i}$, above the critical width set by the electron skin depth. The flattening of equilibrium profiles--particularly the electron temperature as shown in Fig.~\ref{fig:flatten_profiles_tm}--becomes increasingly pronounced, leading to strong profile corrugations. The corrugated profiles enhance the perturbed bootstrap current $\delta J_\mathrm{e}^\mathrm{bs}$, which is radially averaged and presented in Fig.~\ref{fig:teaing-only_fluxes}(b) in units of MA/m$^2$. This current allows further broadening of the islands
originating with TMs and amplifies tearing activity, a process characteristic of NTMs \cite{buttery2000neoclassical,la2006neoclassical}. In return, the NTMs drive electromagnetic heat flux at large-island locations, as illustrated in Fig.~\ref{fig:flatten_profiles_tm}(c), and the electromagnetic flux peaks at the radial location of strong flattening. The island widths continue to increase until they saturate in the quasi-stationary state at $t\gtrsim 500$.

The heat fluxes averaged over the quasi-stationary state are summarized in Table~\ref{table:heat_fluxes}. Because TMs are active over this range of wavenumbers, the electromagnetic electron heat flux $\langle Q_\mathrm{e}^\mathrm{em}\rangle$ dominates all other contributions in the tearing-only case. Since the NTM is strongly driven at the $q=4/3$ resonant surface, the electromagnetic heat flux measured in the quasi-stationary state is therefore dominated at the $n=3$ mode, with the ratios of $\langle Q_{\mathrm{e},n=3}^\mathrm{em}\rangle/\langle Q_{\mathrm{e},n=1}^\mathrm{em}\rangle\approx6$ and $\langle Q_{\mathrm{e},n=3}^\mathrm{em}\rangle/\langle Q_{\mathrm{e},n=2}^\mathrm{em}\rangle\approx2$. It also exhibits large temporal fluctuations, with a standard deviation of $\sigma^\mathrm{tearing-only}(\langle Q_\mathrm{e}^\mathrm{em}\rangle)=7.91$, in gyro-Bohm units $Q_\mathrm{GB}=c_\mathrm{s}\rho_\mathrm{s}^2 n_0T_\mathrm{e}/R_0^2$. 

For this tearing-only system, it has thus been shown that the combination of temperature profile flattening--i.e., the profile corrugation that enhances the generation of the perturbed bootstrap current, amplifying magnetic islands--and mode coupling governs the dynamics of the system. The impact of ETG turbulence on these processes in the form of multi-scale interactions can alter the system evolution.

\begin{table}[h!]
\begin{tabular}[c]{l c c c} 
\hline\hline
Simulation&~~~~$\langle Q_\mathrm{e}^\mathrm{em}\rangle$~~~~&~~~~$\langle Q_\mathrm{e}^\mathrm{es}\rangle$~~~~&~~~~$\langle Q_\mathrm{i}^\mathrm{es}\rangle$~~~~\\[0.5ex] \hline 
 Tearing-only~~&6.43& 0.75 & 0.09\\
 ETG-only & 0.37 & 0.95 & 0.32\\
 Multi-scale &0.87 & 0.59& 0.15\\[0.5ex] 
\hline\hline
\end{tabular}
\caption{\label{table:heat_fluxes} Ensemble-averaged heat fluxes in gyro-Bohm units $Q_\mathrm{GB}=c_\mathrm{s}\rho_\mathrm{s}^2 n_0T_\mathrm{e}/R_0^2$, averaged over the quasi-stationary state, for the different nonlinear systems. The tearing-only system largely drives an electromagnetic electron heat flux $\langle Q_\mathrm{e}^\mathrm{em}\rangle$, while the ETG-only system dominantly generates an electrostatic electron heat flux  $\langle Q_\mathrm{e}^\mathrm{es}\rangle$.  The multi-scale system shows lower fluxes when compared to those of the two single-scale systems.}
\end{table}

\subsection{Nonlinear system of ion-scale ETG}
\begin{figure}
\includegraphics[scale=0.5,trim={0.7cm 1.35cm 1.6cm 2.1cm},clip]{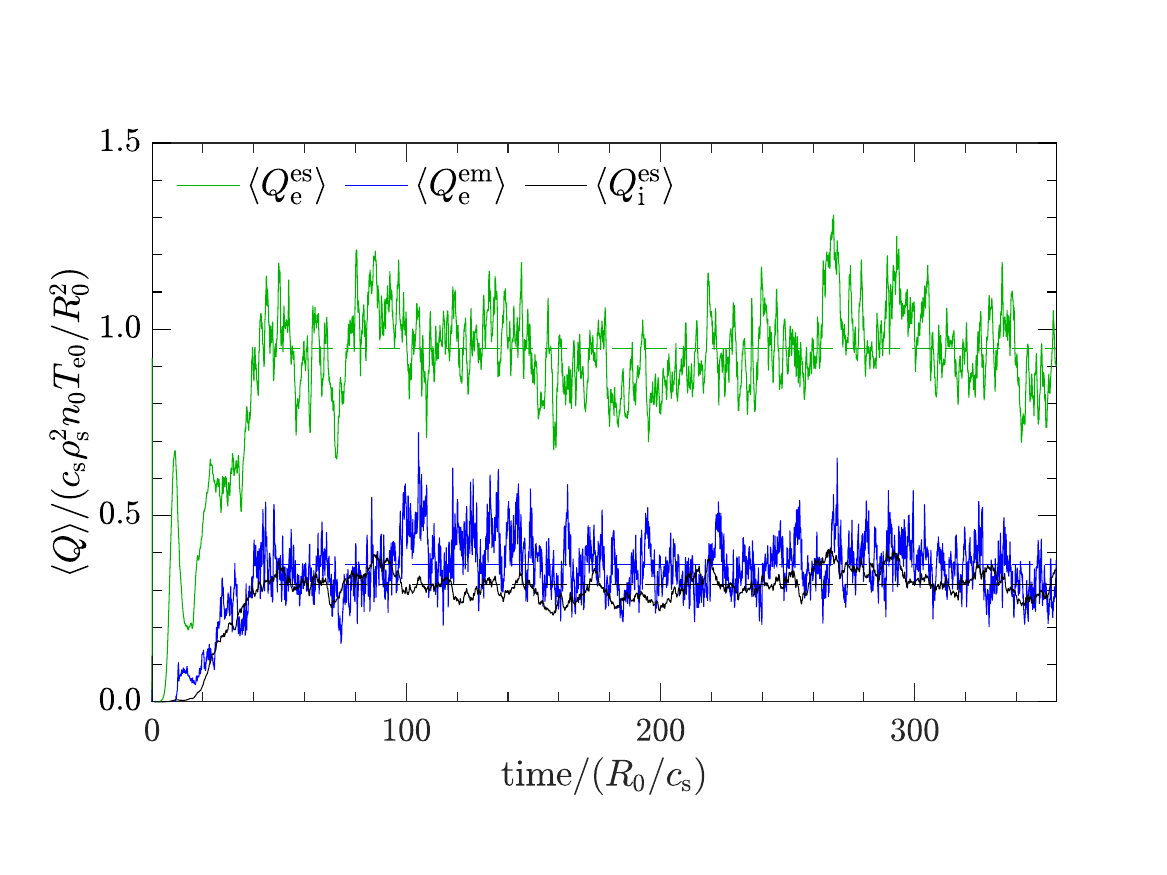} 
\caption{\label{etg_fluxes} Time history of ensemble-averaged heat fluxes in the ETG-only system. The electrostatic electron heat flux $\langle Q_\mathrm{e}^\mathrm{es}\rangle$ (green) represents ETG evolution, with rapid growth at early times and nonlinear saturation at $t\gtrsim40$. The horizontal dashed lines represent the time-averaged fluxes, averaging from $t=50$, presented in Table I.
}
\end{figure}
\begin{figure}
\includegraphics[scale=0.5]{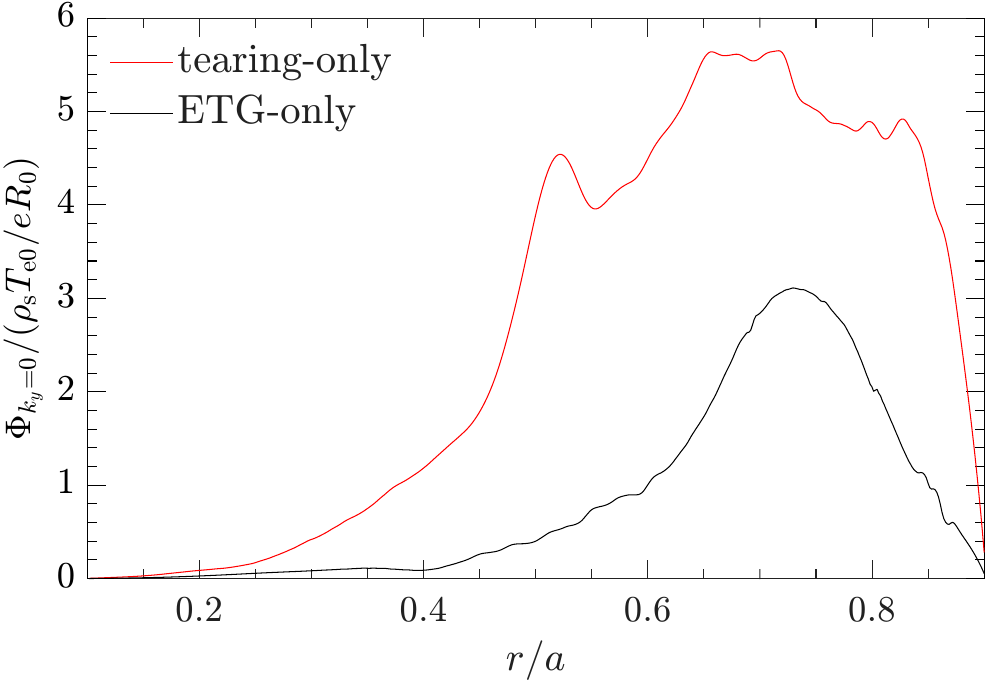}
\caption{\label{fig:zonal_flow}Radial profiles of the zonal potential $\Phi_{k_y=0}$, representing ZFs of the tearing-only and ETG-only systems. The ETG-only system nonlinearly generates weak ZFs, with amplitudes weaker than those obtained from the tearing-only system.}
\end{figure}
\begin{figure}
\centering
\includegraphics[scale=0.496]{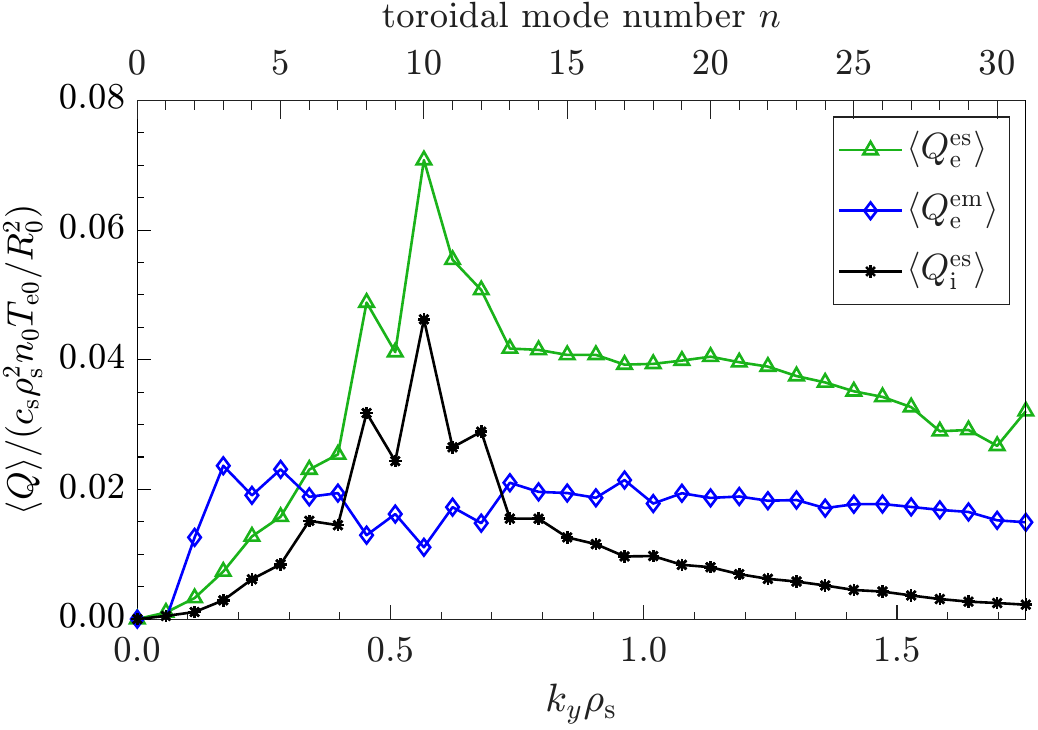} 
\caption{\label{fig:etg_flux_spectra}Heat-flux spectra of the ETG-only system, showing that the electrostatic heat flux $Q_\mathrm{e}^\mathrm{es}$ (green) is driven strongly at the ion scale near $n=10$ ($k_y\approx 0.56$) by the ion-scale ETG. The electromagnetic heat flux $Q_\mathrm{e}^\mathrm{em}$ is driven by low-$k_y$ and the subdominant MTMs, while the electrostatic ion heat flux $Q_\mathrm{i}^\mathrm{es}$ is driven by subdominant ITGs.}
\end{figure}

\begin{figure}
\includegraphics[scale=0.535,trim={1.4cm 0.3cm 2cm 0.5cm},clip]{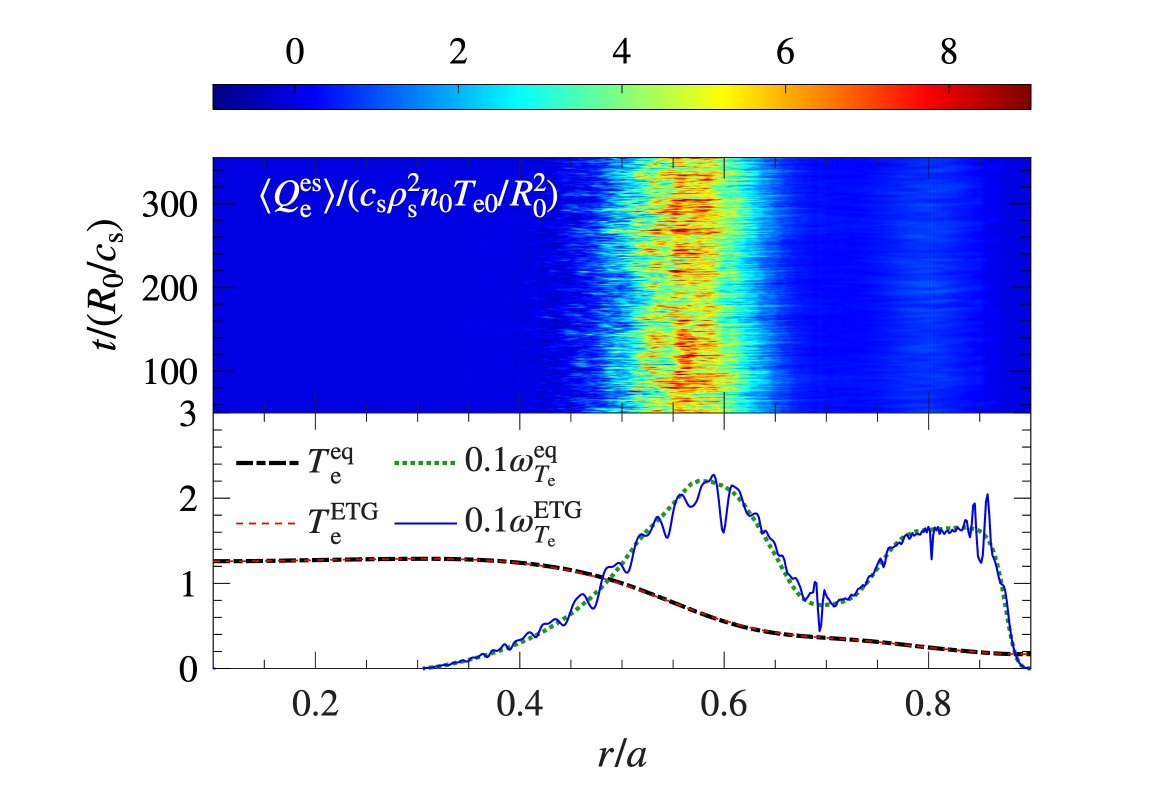} 
\caption{\label{fig:etg_flux_profile} (Top) Evolution of the electrostatic electron heat flux $\langle Q_\mathrm{e}^\mathrm{es}\rangle$ and (bottom) time-averaged electron temperature profile and the corresponding gradient of the ETG-only system. The equilibrium profiles are plotted in the bottom panel. The ETG-driven turbulence generates strong heat flux in the region of high electron temperature gradient $\omega_{T\mathrm{e}}$. Unlike the tearing-only system, this simulation gives rise to only small perturbations in the temperature profiles created by MTMs such that no large corrugations are observed.}
\end{figure}
A nonlinear ion-scale ETG simulation incorporating 31 Fourier harmonics of $n=1$ as well as $n=0$ in the system is performed with the experimental density and temperature gradients, but without the parallel current density gradient--i.e., without shifted velocity in the background distribution, to prevent contributions from the global-scale drift-TM. The absence of shifted velocity does not have direct impact on ETGs since the modes are essentially unaffected by the current density (cf.~Fig.~2). The simulation is referred to as the \textit{ETG-only} system. Since the ETG instability grows much faster than the tearing-type instabilities, the system reaches saturation on a comparatively short timescale. Low-$k_y$ MTMs may still play a role here, as well as the subdominant MTMs as they appear within the same wavenumber range as the ETGs. 

ETGs are electrostatic instabilities \cite{dorland2000electron}, and their nonlinear dynamics can be characterized through the evolution of the electrostatic (es) electron heat flux $Q_\mathrm{e}^\mathrm{es}$, as defined in Eq.~(\ref{eq:heat_fluex}). The time evolution of the ensemble-averaged electrostatic electron heat flux $\langle Q_\mathrm{e}^\mathrm{es} \rangle$ is shown in Fig.~\ref{etg_fluxes}. The linear phase of the system is short-lived, as indicated by a sharp rise in the heat flux at $t\lesssim 10$, owing to the rapid growth of strongly unstable modes. As mode coupling enables nonlinear interactions \cite{lin2005role}, the system transitions to a quasi-stationary state by $t\approx50$.

Many types of microturbulence rely on ZFs for turbulence saturation, where ZFs can act as turbulent-eddy shearing agents \cite{hahm2024exb} or energy-transfer mediator \cite{li2024limit}. The role of ZFs in ETG-turbulence saturation, however, is not universal. Some studies found the ZFs play a critical role in turbulence saturation \cite{howard2016multi, pueschel2020multi, parker2006fine}, while others reported that the saturation depends on other mechanisms \cite{kim2003collisional,walker2023etg}. To assess the role of ZFs in the ion-scale-ETG-only saturation, the ZFs are first numerically eliminated from the simulation, and the resulting heat flux is evaluated. In this case, $\langle Q_\mathrm{e}^\mathrm{es}\rangle$ only slightly increases. Another test is done by imposing external ZFs during the ETG nonlinear evolution, and in this case the heat flux is significantly reduced as the ZF strength increases. This indicates that ZFs can indeed contribute to ETG saturation. The slight increase in the heat flux in the former test suggests that the ETGs only weakly generate ZFs; the ZFs generated by the ETG-only system is even smaller than that in the TM-only system, i.e., $\Phi_{k_y=0}^\mathrm{tearing-only}/\Phi_{k_y=0}^\mathrm{ETG-only}\sim 3$, as shown in Fig.~\ref{fig:zonal_flow}.

The corresponding heat flux spectra obtained from the ETG-only system are shown in Fig.~\ref{fig:etg_flux_spectra}. The electrostatic electron heat flux peaks at $k_y \approx 0.56$ and decreases towards higher $k_y$ with $n\approx 30$. A simulation incorporating higher mode numbers for the electron scale exhibits a substantial enhancement of $\langle Q_\mathrm{e}^\mathrm{es}\rangle$. However, the role of electron-scale ETGs in multi-scale interactions is beyond the scope of this study, as such a simulation would need to span scales from the MHD scale to the electron scale, which is inaccessible with current computational resources; the study here thus focuses on only the MHD-to-ion-scale modes. 

The subdominant electromagnetic spectrum indicates that MTMs are excited within the same wavenumber range as ETGs, and low-$k_y$ modes dominantly contribute to $\langle Q_\mathrm{e}^\mathrm{em}\rangle$. The $n=1$ drift-TM, however, remains inactive, because its driving mechanism in the form of $\nabla J_\parallel$ is absent in the present ETG-only simulation.

Figure~\ref{fig:etg_flux_profile} illustrates the spatial-temporal profile of $\langle Q_\mathrm{e}^\mathrm{es}\rangle$. The heat flux is strongly driven around the peak of the electron temperature gradient, with a fast decline away from the peak. The flux level is much weaker near $r/a = 0.8$ despite a comparably strong normalized electron temperature gradient, owing to stronger ZFs  at the location (see Fig.~\ref{fig:zonal_flow}), which act to suppress the turbulence. The electron temperature profile exhibits only minimal flattening, suggesting that the low-$k_y$ and subdominant MTMs produce only weak perturbations. Unlike the tearing-only setup discussed in Sec. V, these tearing instabilities neither generate significant magnetic islands nor produce strong profile corrugations that would induce perturbed bootstrap current, and facilitating NTMs. While the subdominant MTMs do contribute to the electromagnetic component of the electron heat flux within the ETG wavenumber range, the electromagnetic heat flux remains much smaller than that in the tearing-only system.

Time-averaged heat fluxes over the quasi-stationary state are summarized in Table~\ref{table:heat_fluxes}. The electrostatic electron heat flux is the dominant transport channel, while all other contributions remain subdominant. A finite ion heat flux is also observed within the same wavenumber range. This behavior is analogous to the tearing-only systems in which ITG modes are subdominant yet still contribute a moderate amount of transport.

\section{Multi-Scale TM-ETG Turbulence}
\begin{figure}
\includegraphics[scale=0.5]{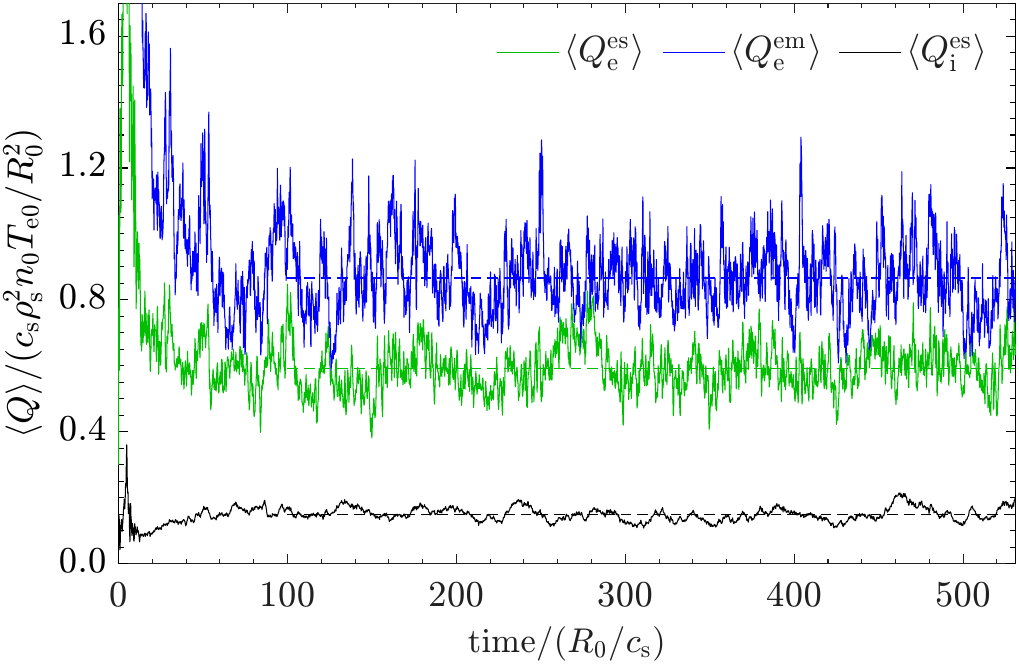} 
\caption{\label{fig:multiscale_fluxes} Time history of ensemble-averaged heat fluxes in the multi-scale system. Here, $t=0$ denotes the moment when the ion-scale wavenumbers are added to the system. The system reaches saturation rapidly since ion-scale ETGs evolve quickly. The horizontal dashed lines represent the time-averaged fluxes. Compared to the single-scale systems, the fluxes are lower.
}
\end{figure}
A multi-scale TM–ETG simulation is performed by adding Fourier modes resolving ion-scale ETGs into a tearing-only simulation that had already been evolved to a quasi-stationary state. The multi-scale system contains the same wavenumber resolution as the ETG-only simulation, and is evolved until a new quasi-stationary state is reached for several TM timescales $\tau_\mathrm{drift-TM}\sim1/|\gamma_\mathrm{drift-TM}^\mathrm{linear}|\approx40\,R_0/c_\mathrm{s}$. This approach reduces computational cost by allowing the small-scale modes that evolve rapidly to develop within a system that already contains the slowly-evolving large-scale modes \cite{mariani2021experimental,
jitsuk2024global,
jitsuk2026turbulent,
poli2009behavior}. 

The heat-flux results for the TM–ETG interaction are shown in Fig.~\ref{fig:multiscale_fluxes}, and the ensemble-averaged fluxes are summarized in Table~\ref{table:heat_fluxes}. 

In the multi-scale system, the electromagnetic heat flux $\langle Q_\mathrm{e}^\mathrm{em}\rangle=0.87$, is substantially lower than that of the tearing-only system. The temporal behavior of the two systems also differs significantly. In the tearing-only system, the heat flux exhibits large fluctuations with a standard deviation $\sigma^\mathrm{tearing-only}(\langle Q_\mathrm{e}^\mathrm{em}\rangle)=7.91$. In the multi-scale system, the flux remains comparatively steady, with $\sigma^\mathrm{multiscale}(\langle Q_\mathrm{e}^\mathrm{em}\rangle)=0.11$. Both the reduced heat flux and the more quiescent fluctuations are results of the presence of ion-scale fluctuations, attributed to two different factors.

The first factor is the broader wavenumber range available in the multi-scale system. The presence of small-scale modes facilitates energy transfer from large to small scales, where it can be dissipated more efficiently \cite{doerk2011gyrokinetic}, thereby reducing turbulence levels and suppressing large-amplitude fluctuations. This mechanism relies on the availability of small-scale modes rather than on ETG turbulence specifically.

The interpretation is supported by a test simulation in which ETG turbulence is removed, by employing large-scale drift-TMs together with low- and high-$k_y$ MTMs while excluding the electrostatic potential from the simulation. The setup is the same as the multi-scale system, except here $\Phi=0$. In this case, the electromagnetic heat flux decreases to $\langle Q_\mathrm{e}^\mathrm{em}\rangle = 0.70$, compared to 6.43 in the tearing-only system, while the variability level is reduced to $\sigma(\langle Q_\mathrm{e}^\mathrm{em}\rangle)=0.05$. These results demonstrate that the reduction in fluctuation level is associated with the availability of small-scale modes rather than ETG turbulence itself. However, the saturated heat flux should not be directly compared with that of the multi-scale system because removing $\Phi$ alters the field equations, which consequently modifies $A_\parallel$, directly entering the calculation of the electromagnetic heat flux. Therefore, this test simulation with 32 Fourier modes only demonstrates that the presence of ion-scale modes reduces both the heat flux and its fluctuations.

\begin{figure}
\centering
\includegraphics[scale=0.4,trim={0.25cm 0.25cm 0.5cm 0.55cm},clip]{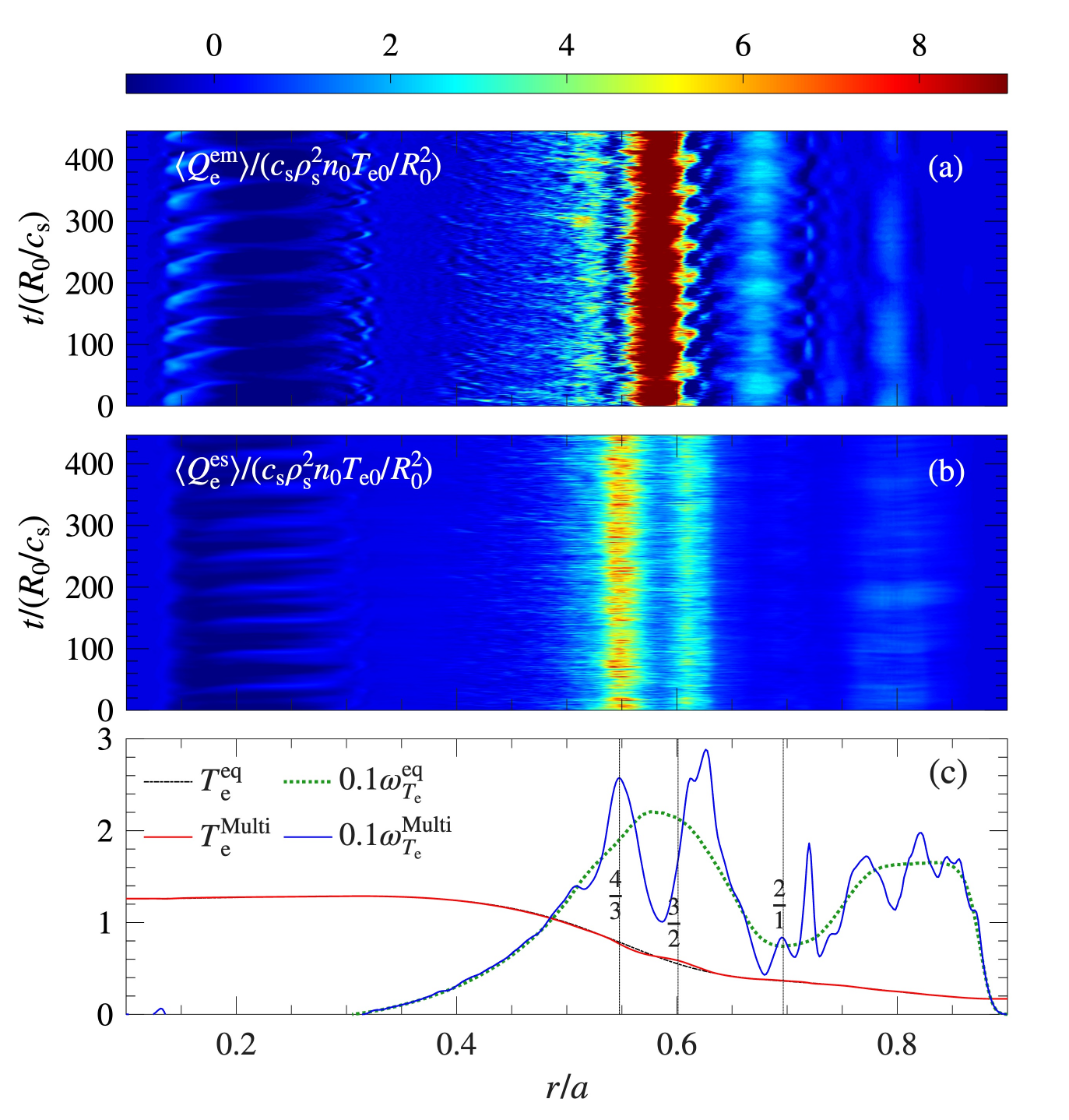} 
\caption{\label{fig:profile_em_evolution} (a) Evolution of profile of electromagnetic heat flux $\langle Q_\mathrm{e}^\mathrm{em}\rangle$ from the multi-scale system, showing strong heat flux generated at the corrugated temperature $T_\mathrm{e}^\mathrm{Multi}$, presented with its gradient $\omega_{T\mathrm{e}}$ in panel (c). (b) Evolution of profile of electrostatic heat flux from the same multi-scale simulation, showing heat-flux suppression at the corrugated location.}
\end{figure}

The second factor is the activity of NTMs. As in the tearing-only system, the electromagnetic heat flux is primarily driven by NTMs, which are strengthened by the perturbed bootstrap current associated with corrugations in the electron temperature profile. Since such corrugations also exist in the multi-scale system, the perturbed bootstrap current and NTMs continue to contribute significantly to the electromagnetic heat transport. As shown in Fig.~\ref{fig:profile_em_evolution}(a), the largest contributions to $\langle Q_\mathrm{e}^\mathrm{em}\rangle$ are localized near the $3/2$ rational surfaces, where the temperature corrugations are most pronounced, due to overlapping of the $3/2$ and $4/3$ islands. The reduction in $\langle Q_\mathrm{e}^\mathrm{em}\rangle$--when compared to the tearing-only system--attributed to weaker corrugations resulting from ETG turbulence, and hence less NTM activity. ETG turbulence partially restores the electron temperature profile by reducing both the depth and width of the corrugations. This restoration occurs because local variations in turbulent heat transport act to smooth the corrugated profile, driving it, on average, toward the equilibrium state, leading to reduced NTM activity and lower electromagnetic heat transport. However, ETG turbulence can not fully restore the original temperature profile because tearing modes continuously flatten it. The competition between TM-induced profile flattening and ETG-driven profile restoration establishes an intermediate level of profile corrugation. As a result, the electromagnetic heat flux in the multi-scale system is lower than in the tearing-only system but higher than in the ETG-only system.

It is also important to note that certain ETG branches can generate strong zonal flows or zonal magnetic fields \cite{kim2003collisional,walker2023etg,holland2002electromagnetic}. Zonal magnetic fields play an important role in MTM saturation. Therefore, the inclusion of electron-scale ETG dynamics may provide an additional mechanism for suppressing MTM and possibly NTM activity through zonal-field regulation, further reducing the electromagnetic heat flux.

For the electrostatic electron heat flux $\langle Q_\mathrm{e}^\mathrm{es}\rangle$, the multi-scale system yields a value of 0.59, which is lower than that obtained in the ETG-only system. Similar to the ETG-only case shown in Fig.~\ref{fig:etg_flux_profile}, the electrostatic electron heat flux is primarily driven near the peak of the electron temperature gradient. The presence of profile corrugations reduces the local temperature gradient and consequently weakens the turbulent drive. This reduction is particularly pronounced when a corrugation develops near the location of the maximum electron temperature gradient, as shown in Fig.~\ref{fig:profile_em_evolution}(b). As a result, the electrostatic heat transport is significantly reduced in this region.

\begin{figure}
\centering
\includegraphics[scale=0.425]{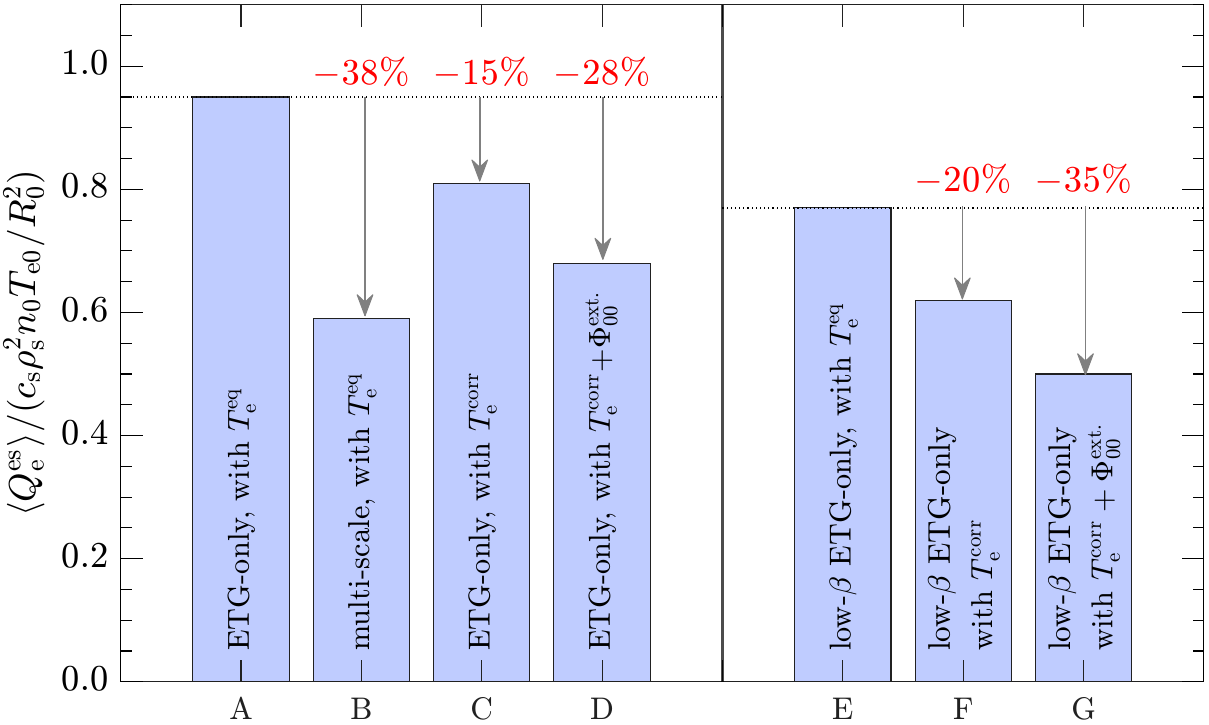} 
\caption{\label{etg_flux_bars}Ensemble-averaged electrostatic electron heat flux $\langle Q_\mathrm{e}^\mathrm{es}\rangle$ from different scenarios. The bars on the left partition (A-D) are from ETG simulations with experimental $\beta$, containing activity of subdominant MTMs, those on the right partition (E-G) are from low-$\beta$ cases, where activity of electromagnetic modes can be neglected. The values verify that the profile corrugations in the multi-scale system lead to a reduction of $\langle Q_\mathrm{e}^\mathrm{es}\rangle$.}
\end{figure}

To verify this interpretation, an additional ETG-only simulation is performed using a corrugated electron temperature profile $T_\mathrm{e}^\mathrm{corr}$ extracted from the multi-scale system. In this setup, no large-scale TM activity is present; instead, the corrugated profile is imposed as the equilibrium to mimic the conditions of the multi-scale simulation. As shown in Fig.~\ref{etg_flux_bars}, the electrostatic heat flux from the ETG-only with profile corrugations (bar C) is indeed reduced compared to the that without the corrugations (the baseline bar A), confirming that the profile corrugation near the peak of the ETG drive weakens turbulent transport. However, the amount of reduction is still smaller than that observed in the multi-scale system. This discrepancy comes from the presence of subdominant MTMs in the simulation, which influence the turbulence level, and can not be simply removed in the experimental-$\beta$ simulation. To suppress MTM activity and isolate the effect of profile corrugations, a low-$\beta$ test without $\nabla J_\parallel$ was performed, as shown on the right-hand side of Fig.~\ref{etg_flux_bars} (bars E-G), where MTM activity is significantly reduced. The baseline ETG-only simulation without external profile corrugations (bar E) produces a lower heat flux than the corresponding finite-$\beta$ case (bar A). Introducing profile corrugations (bar F) further reduces the heat flux by approximately 20\% relative to the non-corrugated case. While substantial, this reduction is still smaller than the 38\% reduction observed in the multi-scale system, indicating that profile corrugations alone cannot fully account for the observed suppression of turbulent transport.

Another potential mechanism for cross-scale transport effects is the influence of TM-driven ZFs, which is discussed in Section IV.B in the context of ETG-driven turbulence. The ZF level, represented by the amplitude of the zonal potential $\Phi_{k_y=0}$, is lower in the ETG-only system than in the multi-scale system ($\Phi_{k_y=0}=3.7$ and 6.6, respectively). To assess the impact of this difference, the ``missing'' zonal-flow amplitude was externally added to the ETG-only simulation with the corrugated electron temperature profile (bar G). This additional ZF drive reduces the electrostatic heat flux, bringing it closer to the value obtained in the multi-scale system (bar B).

However, in the present high-$\beta$ case, the imposed ZFs (bar D) alone cannot fully reproduce the multi-scale result. The remaining discrepancy arises because the subdominant MTMs and low-$k_y$ MTMs continue to smooth the electron temperature profile, thereby weakening the profile corrugation and producing a heat flux that remains higher than in the multi-scale system. In the low-$\beta$ case, compensating for the missing ZFs alone reduces the heat flux by nearly the same percentage as observed in the multi-scale system. These results suggest that the reduced electrostatic transport in the present multi-scale system results from the combined effects of TM-induced profile corrugation and the enhanced ZFs generated by tearing instabilities; a similar process has been reported in a radially local MTM-ETG multiscale study \cite{pueschel2020multi}.

The dynamical role played by ITGs in any other systems studied here is insignificant, as the modes are weakly driven and give rise to only a small electrostatic ion heat flux $\langle Q_\mathrm{i}^\mathrm{es}\rangle$. However, the behavior of the ITG-driven heat flux, when the ETG-only and multi-scale systems are compared, gives consistent results with the preceding analyses, which verify the role of ZFs generated by the tearing instabilities in suppression the ETG-driven heat flux in addition to the reduction by profile corrugation. Because these ITGs are characterized as toroidal ITGs \cite{horton1981toroidal,jitsuk2024multiscaleb}, their saturation relies on ZFs as energy-transfer mediators \cite{terry2018saturation}. The ZFs generated by the tearing instability allow energy transfer to stable ITG modes \cite{terry2018saturation}, and the fluxes are reduced by 53\%, a similar outcome as for the ETG-driven flux. 


\section{Discussion and Conclusion}

Many multi-scale computations have been shown to capture important physical processes that may have been missed during single-scale calculations, including the interactions of MHD-scale and ion-scale turbulence. Here, with the use of realistic equilibrium profiles from the TCV experiment, multi-scale simulations of the interactions between MHD-scale tearing instabilities (including NTM) and ion-scale ETG have demonstrated that the turbulent fluxes obtained in the single-scale systems overestimate those obtained in the multi-scale system, and vital physical processes have been revealed. 

In the single-scale TM-only system, the modification of the electron temperature profile plays an important role. The profile evolution generates a perturbed bootstrap current, which reduces the total current inside the seeded magnetic island, driving island growth, and causing the islands to evolve into NTMs. The resulting NTM activity enhances the electromagnetic electron heat flux. The absence of smaller-scale modes acting as energy sinks limits the dissipation of the turbulent energy, further maintaining turbulence fluctuations at higher levels. These two effects combine to produce a strong electromagnetic electron heat flux with large temporal fluctuations.

In the ETG-only system, the electrostatic electron heat flux is driven by ETG turbulence and strongly dependent on the electron temperature gradient. The electron temperature profile in this system remains, on average, close to the equilibrium profile, and the heat flux is concentrated near the peak of the temperature gradient. The subdominant MTMs do not significantly modify the profile or introduce profile corrugations, allowing strong ETG-driven transport to persist. In this ion-scale-ETG-only system, ZFs can act as a turbulence regulator.  Although ETG turbulence itself does not generate strong ZFs, externally imposed zonal flows substantially reduce the electrostatic heat flux, demonstrating their suppression effect.

In the multi-scale system, electron-temperature-profile flattening caused by NTMs reduces the ETG drive and consequently modifies ETG-driven transport. Since ETG turbulence is strongest near the peak of the temperature gradient, profile flattening by tearing instabilities decreases the available driving gradient and reduces the electrostatic electron heat flux. Furthermore, tearing-type instabilities nonlinearly generate zonal flows, which provide an additional mechanism for suppressing electrostatic transport. If the profile evolution were allowed to proceed freely, the reduction in transport would likely be even more pronounced.

Resolving ion-scale dynamics in the multi-scale simulation not only introduces ion-scale ETG turbulence but also inadvertently captures subdominant MTMs, which grow somewhat more slowly than ETGs. These modes act as an energy sink, facilitating energy transfer from large-scale drift-TMs and low-$k_y$ MTMs toward smaller scales. As a result, both the electromagnetic heat flux and its fluctuations are reduced. In addition, ETG turbulence mitigates the flux-production property of the NTM islands, reducing the amplitude of electron-temperature-profile corrugations. This profile restoration weakens the perturbed bootstrap current and reduces the electromagnetic transport associated with tearing-type instabilities.

The simulations presented in this study are intended to elucidate the physical processes governing multi-scale turbulence interactions rather than to provide a precise prediction of experimental fluxes. Therefore, any comparisons of the total heat flux with experimental measurements should be undertaken with caution. The simulations employ a gradient-driven approach, in which the equilibrium profiles are effectively fixed and cannot evolve significantly over time. This limitation is particularly relevant for large-scale tearing modes developing into NTMs, whose dynamics depend sensitively on profile flattening. In addition, the simulations rely on self-generated zonal flows, whose amplitude may also depend on the evolution of the background profiles.

Despite these limitations, the simulations provide important physical insight into multi-scale transport. They demonstrate that single-scale simulations cannot capture the cross-scale interactions that can affect transport. Examples include the competition between TM-induced profile corrugation and ETG-driven profile restoration and the suppression of ETG turbulence by TM-generated zonal flows. These interactions fundamentally modify both turbulence dynamics and transport saturation, emphasizing the importance of multi-scale physics for understanding plasma transport.
\\

\section*{Acknowledgments}
The authors express sincere gratitude to R. Bigue on the discussion of tearing instabilities simulations and to A. Frank and J.W.I.~Tumbokon on the discussion of TCV experiments and involved diagnostic tools. 

This work has been supported by the National Science Foundation through ACCESS computing resources allocation No. TG-PHY130027 and in part by the Swiss National Science Foundation.

This work has been carried out within the framework of the EUROfusion Consortium,
partially funded by the European Union via the Euratom Research and Training Program (Grant Agreement No.~101052200-EUROfusion). Views and opinions expressed are, however, those of the authors only and do not necessarily reflect those of the European Union or the European Commission. Neither the European Union nor the European Commission can be held responsible for them.


\begin{thebibliography}{99}
\bibliographystyle{apsrev}

\bibitem{fasoli2023essay}
A.~Fasoli, \textit{Phy.~Rev.~Lett.} \textbf{130}, 220001 (2023).

\bibitem{chapman2009improve}
B.E.~Chapman, J.W.~Ahn, A.F.~Almagri, J.K.~Anderson, F.~Bonomo, D.L.~Brower, D.R.~Burke, K.~Caspary, D.J.~Clayton, S.K.~Combs, \textit{et al.}, \textit{Nucl.~Fusion} \textbf{49}, 104020 (2009).

\bibitem{klinger2001chaos}
T.~Klinger, C.~Schr\"oder, D.~Block, F.~Greiner, A.~Piel, G.~Bonhomme, and V.~Naulin, \textit{Phys.~Plasmas} \textbf{8}, 1961 (2001).

\bibitem{staebler2007a}
G.M.~Staebler, J.E.~Kinsey, and R.E.~Waltz, \textit{Phys. Plasmas} \textbf{14}, 055909 (2007).

\bibitem{citrin2015real}
J.~Citrin, S.~Breton, F.~Felici, F.~Imbeaux, T.~Aniel, J.F.~Artaud, B.~Baiocchi, C.~Bourdelle, Y.~Camenen, and J.~Garcia, \textit{Nucl.~Fusion} \textbf{55}, 092001 (2015).

\bibitem{citrin2023fast}
J.~Citrin, P.~Trochim, T.~G\"oerler, D.~Pfau, K. L.~van~de~Plassche, and F.~Jenko, \textit{Phys.~Plasmas} \textbf{30}, 062501 (2023).

\bibitem{degrave2022magnetic}
J.~Degrave, F.~Felici, J.~Buchli, M.~Neuert, B.~Tracey, F.~Carpanese, T.~Ewalds, R.~Hafner, A.~Abdolmaleki,
D.~de~las~Cassas, \textit{et al.}, \textit{Nature} \textbf{602}, 414 (2022).

\bibitem{furth1963finite}H.P.~Furth, J.~Killeen, and M.N.~Rosenbluth, \textit{Phys.~Fluids} \textbf{6}, 459 (1963).

\bibitem{ishizawa2019multi}
A.~Ishizawa, Y.~Kishimoto, and Y.~Nakamura, \textit{Nucl.~Fusion} \textbf{61}, 054006 (2019).

\bibitem{muraglia2025multi}
M.~Muraglia, O.~Agullo, N.~Dubuit, R.~Bigu\'e, and X.~Garbet, \textit{J.~Plasma~Phys.} \textbf{91}, E19 (2025).

\bibitem{hu2014nonlinear}
Z.Q.~Hu, Z.X.~Wang, L.~Wei, J.Q.~Li, and Y.~Kishimoto, \textit{Nucl.~Fusion} \textbf{54}, 123018 (2014).

\bibitem{liu2016on}
T.~Liu, Z.X.~Wang, Z.Q.~Hu, L.~Wei, J.Q.~Li, and Y.~Kishimoto, \textit{Phys.~Plasmas} \textbf{23}, 102508 (2016).

\bibitem{williams2017turbulence}
Z.R.~Williams, M.J.~Pueschel, P.W.~Terry, and T.~Hauff, \textit{Phys.~Plasmas} \textbf{24}, 122309 (2017). 

\bibitem{jitsuk2026turbulent}
T.~Jitsuk, M.J.~Pueschel, P.W.~Terry, and A.~Di~Siena, \textit{Phys.~Rev.~Lett.} \textbf{136}, 015101 (2026).

\bibitem{ishizawa2009thermal}
A.~Ishizawa, and N.~Nakajima, \textit{Nucl.~Fusion} \textbf{49}, 055015 (2009).

\bibitem{pueschel2020multi}
M.J.~Pueschel, D.R.~Hatch, M.~Kotschenreuther, A.~Ishizawa and G.~Merlo, \textit{Nucl.~Fusion} \textbf{60} 124005 (2020).

\bibitem{maeyama2017suppression}
S.~Maeyama, T.-H.~Watanabe, and A.~Ishizawa, \textit{Phys.~Rev.~Lett.} \textbf{119}, 195002 (2017).

\bibitem{belli2025separability}
E.A.~Belli, J.~Candy, I.~Sfiligoi, and W.~Guttenfelder, \textit{Plasma~Phys.~Control.~Fusion} \textbf{67}, 105014 (2025).

\bibitem{sen2009etg}
A.~Sen, R.~Singh, D.~Chandra, P.~Kaw, and D.~Raju, \textit{Nucl.~Fusion} \textbf{49}, 115012 (2009).


\bibitem{mcdevitt2006multiscale}
C.J.~McDevitt and P.H.~Diamond, \textit{Phys.~Plasmas} \textbf{13}, 032302 (2006).

\bibitem{diamond2005zonal}
P.H.~Diamond, S.-I.~Itoh, and T.S.~Hahm, \textit{Plasma~Phys.~Control.~Fusion} \textbf{47}, R35 (2005).

\bibitem{ernst2009role}
D.R.~Ernst, J.~Lang, W.M.~Nevins, M.~Hoffman, Y.~Chen, W.~Dorland, and S.~Parker, \textit{Phys.~Plasmas} \textbf{16}, 055906 (2009).

\bibitem{makwana2012role}
K.D.~Makwana, P.W.~Terry, and J.-H.~Kim, \textit{Phys.~Plasmas} \textbf{19}, 062310 (2010).

\bibitem{ishizawa2007multi}
A.~Ishizawa and N.~Nakajima, \textit{Nucl.~Fusion} \textbf{47}, 1540 (2007).

\bibitem{poli2010gyrokinetics}
E.~Poli, A.~Bottino, W.A.~Hornsby, A.G.~Peeters, T.~Ribeiro, B.D.~Scott and M.~Siccinio, \textit{Plasma~Phys.~Control.~Fusion} \textbf{52}, 124021 (2010).

\bibitem{choi2021interaction}
M.J.~Choi, \textit{Rev.~Mod.~Plasma~Phys.} \textbf{5}, 9 (2021).

\bibitem{carmody2015microturbulence}
D.~Carmody, M.J.~Pueschel, J.K.~Anderson, and P.W.~Terry, \textit{Phys.~Plasmas} \textbf{22}, 012504 (2015).

\bibitem{williams2020impact}
Z.R.~Williams, M.J.~Pueschel, P.W.~Terry, T.~Nishizawa, D.M.~Kriete, M.D.~Nornberg, J.S.~Sarff, G.R.~McKee, D.M.~Orlov, and S.H.~Nogami, \textit{Nucl.~Fusion} \textbf{60}, 096004 (2020).

\bibitem{hornsby2016the}
W.A.~Hornsby, P.~Migliano, R.~Buchholz, S.~Grosshauser, A.~Weikl, D.~Zarzoso, F.J.~Casson, E.~Poli, and A.G.~Peeters, \textit{Plasma~Phys.~Control.~Fusion} \textbf{58}, 014028 (2016).

\bibitem{widmer2025is}
F.~Widmer, E.~Poli, A.~Mishchenko, A.~Ishizawa, T.~Hayward-Schneider, A. Bottino, \textit{Phys.~Plasmas} \textbf{33}, 050703 (2026).

\bibitem{lahaye2006neoclassical}
R.J.~La~Haye, \textit{Phys.~Plasmas} \textbf{13}, 055501 (2006).

\bibitem{garcia2024stable}
J.~Garcia, Y.~Kazakov, R.~Coelho, M.~Dreval, E.~de~la~Luna, E.R.~Solano, Ž.~Štancar, J.~Verela, M.~Baruzzo, E.~Belli, \textit{et al.}, \textit{Nat.~Commun.} \textbf{15}, 7846 (2024).


\bibitem{lahaye2022disruptive}
R.J.~La~Haye, C.~Chrystal, E.J.~Strait, J.D.~Callen, C.C.~Hegna, E.C.~Howell, M.~Okabayashi, and R.S. Wilcox, \textit{Nucl.~Fusion} \textbf{62}, 056017 (2022).

\bibitem{kong2022physics}
M.~Kong, F.~Felici, O.~Sauter, C.~Galperti, T.~Vu, C.J.~Ham, T.C.~Hender, M.~Maraschek, M.~Reich, \textit{et al.}, \textit{Plasma~Phys.~Control.~Fusion} \textbf{64} 044008 (2022).

\bibitem{isayama2009neoclassical}
A.~Isayama, G.~Matsunaga, T.~Kobayashi, S.~Moriyama, N.~Oyama, Y.~Sakamoto, T.~Suzuki, H.~Urano, N.~Hayashi, Y.~Kamada, \textit{Nucl.~Fusion} \textbf{49}, 055006 (2009).

\bibitem{zohm2007control}
H.~Zohm, G.~Gantenbein, F.~Leuterer, A.~Manini, M.~Maraschek, Q.~Yu, and the ASDEX Upgrade Team, \textit{Nucl.~Fusion} \textbf{47}, 228 (2007).

\bibitem{cazabonne2023experimental}
J.~Cazabonne, P.~Donnel, S.~Coda, J.~Decker, G.~Di~Giannatale, A.~Iantchenko, U.~Kumar, Y.~Peysson, L.~Porte, S.~Rien\"acker, \textit{et al.}, \textit{Plasma~Phys.~Control.~Fusion} \textbf{65}, 104001 (2023). 

\bibitem{skyllas2023on}
M.M.~Skyllas, ``On the impact of electron cyclotron current drive on plasma turbulence,''
\textit{M.Sc. thesis} (Eindhoven University of Technology, 2023)

\bibitem{skyllas2026submitted}
M.M.~Skyllas \textit{et al.} (submitted).

\bibitem{sarff1995transport}
J.S.~Sarff, A.F.~Almagri, M.~Cekic, C.‐S.~Chiang, D.~Craig, D.J.~Den~Hartog, G.~Fiksel, S.A.~Hokin, R.W.~Harvey, and H.~Ji, \textit{Phys.~Plasmas} \textbf{2}, 2440 (1995).

\bibitem{duff2018observation}
J.R.~Duff, Z.R.~Williams, D.L.~Brower, B.E.~Chapman, W.X.~Ding, M.J.~Pueschel, J.S.~Sarff, and P.W.~Terry, \textit{Phys.~Plasmas}, \textbf{25}, 010701 (2018).

\bibitem{thuecks2017evidence}
D.J.~Thuecks, A.F.~Almagri, J.S.~Sarff, and P.W.~Terry, \textit{Phys.~Plasmas} \textbf{24}, 022309 (2017).

\bibitem{ren2011experimental}
Y.~Ren, A.F.~Almagri, G.~Fiksel, S.C.~Prager, J.S.~Sarff, and P.W.~Terry, \textit{Phys.~Rev.~Lett.} \textbf{107}, 195002 (2011).

\bibitem{nishizawa2019direct}
T.~Nishizawa, A.F.~Almagri, J.K.~Anderson, W.~Goodman, M.J.~Pueschel, M.D.~Nornberg, S.~Ohshima, J.S.~Sarff, P.W.~Terry, and Z.R.~Williams, \textit{Phys.~Rev.~Lett.}, \textbf{122}, 105001 (2019).

\bibitem{kong2020on}
M.~Kong, O.~Sauter, F.~Felici, G.M.D.~Hogeweij, A.~Merle, S.~Nowak and the TCV Team, \textit{Nucl.~Fusion} \textbf{60}, 026002 (2020).

\bibitem{gorler2011the}
T.~G\"{o}rler, X.~Lapillonne, S.~Brunner, T.~Dannert, F.~Jenko, F.~Merz, and D.~Told, \textit{J.~Comput.~Phys.} \textbf{230}, 7053 (2011).

\bibitem{jenko2000electron}
F.~Jenko, W.~Dorland, M.~Kotschenreuther, and B.N.~Rogers, \textit{Phys.~Plasmas} \textbf{7}, 1904 (2000).

\bibitem{brizard2000variational}
A.J.~Brizard, \textit{Phys.~Plasmas} \textbf{7}, 4816 (2000).

\bibitem{merz2008gyrokinetic}
F.~Merz, ``Gyrokinetic Simulation of Multimode Plasma Turbulence,'' \textit{Ph.D. thesis} (Universit\"at M\"unster, 2008).

\bibitem{di2025understanding}
A.~Di~Siena, J.~Garcia, G.~Merlo, A.~Ba\~{n}\'{o}n~Navarro, F.~Sheffield, E.~Poli, A.~Ishizawa, Ye.O.~Kazakov, J.~Varela, \textit{et al.}, \textit{Nucl.~Fusion} \textbf{65}, 086019 (2025).

\bibitem{di2018non}
A.~Di~Siena, T.~G\"{o}rler, H.~Doerk, R.~Bilato, J.~Citrin, T.~Johnson, M.~Schneider, E.~Poli, and JET Contributors, \textit{Phys.~Plasmas} \textbf{25}, 042304 (2018).

\bibitem{jitsuk2024global}
T.~Jitsuk, A.~Di~Siena, M.J.~Pueschel, P.W.~Terry, F.~Widmer, E.~Poli, and J.S.~Sarff, \textit{Nucl.~Fusion} \textbf{64}, 046005 (2024).


\bibitem{lutjens1996the}
H.~L\"utjens, A.~Bondeson, and O.~Sauter, \textit{Comput.~Phys.~Commun.} \textbf{97}, 219 (1996).

\bibitem{disiena2019implementation}
A.~Di~Siena, ``Implementation and investigation of the impact of different background distributions in gyrokinetic plasma turbulence studies,'' \textit{Ph.D.~thesis} (Universit\"at, 2019).

\bibitem{pueschel2010hyperdiffusivity}
M.J.~Pueschel, T.~Dannert, and F.~Jenko, \textit{Comput.~Phys.~Commun.} \textbf{181}, 1428 (2010).

\bibitem{drake1977kinetic}
J.F.~Drake and Y.C.~Lee, \textit{Phys.~Fluids} \textbf{20}, 1341 (1977).

\bibitem{porcelli1991collisionless}
F.~Porcelli, \textit{Phys.~Rev.~Lett.} \textbf{66}, 425 (1991).

\bibitem{chen2026benchmark}
Y.M.~Chen, J.~Bao, H.S.~Cai, and Z.X.~Wang, \textit{Phys.~Plasmas} \textbf{33}, 062502 (2026).

\bibitem{hornsby2015the}
W.A.~Hornsby, P.~Migliano, R.~Buchholz, L.~Kroenert, A.~Weikl, A.G.~Peeters, D.~Zarzoso, E.~Poli, and F.J.~Casson, \textit{Phys.~Plasmas} \textbf{22}, 022118 (2015).

\bibitem{doerk2011gyrokinetic}
H.~Doerk, F.~Jenko, M.J.~Pueschel, and D.R.~Hatch, \textit{Phys.~Rev.~Lett.} \textbf{106}, 155003 (2011).

\bibitem{xie2023ballooning}
T.~Xie, S.M.~Mahajan, and D.R.~Hatch, \textit{Phys.~Plasmas} \textbf{30}, 082111 (2023).

\bibitem{predebon2013on}
I.~Predebon and F.~Sattin, \textit{Phys.~Plasmas} \textbf{20}, 040701 (2013).

\bibitem{doerk2012gyrokinetic}
H.~Doerk, F.~Jenko, T.~G\"orler, D.~Told, M.J.~Pueschel, and D.R.~Hatch, \textit{Phys.~Plasmas} \textbf{19}, 055907 (2012).

\bibitem{parisi2020toroidal}
J.F.~Parisi, F.I.~Parra, C.M.~Roach, C.~Giroud, W.~Dorland, D.R.~Hatch, M.~Barnes, J.C.~Hillesheim, N.~Aiba, J.~Ball \textit{et al.,} \textit{Nucl.~Fusion}

\bibitem{zarzoso2015verification}
D.~Zarzoso, F.J.~Casson, W.A.~Hornsby, E.~Poli, and A.G.~Peeters, \textit{Phys.~Plasmas} \textbf{22}, 022127 (2015).

\bibitem{navarro2017effect}
A.~Ba\~n\'on Navarro, L.~Bard\'oczi, T.A.~Carter, F.~Jenko and T.L.~Rhodes, \textit{Plasma~Phys.~Control.~Fusion} \textbf{59}, 034004 (2017).

\bibitem{rutherford1973nonlinear}
P.H.~Rutherford, \textit{Phys.~Fluids} \textbf{16}, 1903 (1973).

\bibitem{buttery2000neoclassical}
R.J.~Buttery, S.~Gunter, G.~Giruzzi, T.C.~Hender, D.~Howell, G.~Huysmans, R.J.~La~Haye, M.~Maraschek, H.~Reimerdes, O.~Sauter, C.D.~Warrick, H.R.~Wilson, and H.~Zohm, \textit{Plasma~Phys.~Control.~Fusion} \textbf{42}, B61 (2000).

\bibitem{la2006neoclassical}
R.J.~La~Haye, \textit{Phys.~Plasmas} \textbf{13}, 055501 (2006).

\bibitem{dorland2000electron}
W.~Dorland, F.~Jenko, M.~Kotschenreuther, and B.N.~Rogers, \textit{Phys.~Rev.~Lett.} \textbf{85}, 5579 (2000).

\bibitem{lin2005role}
Z.~Lin, L.~Chen, and F.~Zonca, \textit{Phys.~Plasmas} \textbf{12}, 056125 (2005).

\bibitem{hahm2024exb}
T.S.~Hahm and G.J.~Choi, \textit{Rev.~Mod.~Plasma~Phys.} \textbf{8}, 30 (2024).

\bibitem{li2024limit}
P.-Y.~Li and P.W.~Terry, \textit{Phys.~Plasmas} \textbf{31}, 102304 (2024).

\bibitem{howard2016multi}
N.T.~Howard, C.~Holland, A.E.~White, M.~Greenwald, J.~Candy, A.J.~Creely, \textit{Phys.~Plasmas} \textbf{23}, 056109 (2016).

\bibitem{parker2006fine}
S.E.~Parker, J.J.~Kohut, Y.~Chen, Z.~Lin, F.L.~Hinton, W.W.~Lee, \textit{AIP~Conf.~Proc.} \textbf{871}, 193 (2006).

\bibitem{kim2003collisional}
E.~Kim, C.~Holland, and P.H.~Diamond, \textit{Phys.~Rev.~Lett} \textbf{91}, 075003 (2003).

\bibitem{walker2023etg}
J.~Walker and D.R.~Hatch, \textit{Phys.~Plasmas} \textbf{30}, 082307 (2023).

\bibitem{mariani2021experimental}
A.~Mariani, N.~Bonanomi, P.~Mantica, C.~Angioni, T.G\"orler, O.~Sauter, G.M.~Steabler,\textit{ et al.}, \textit{Nucl.~Fusion} \textbf{61}, 116071 (2021).

\bibitem{poli2009behavior}
E.~Poli, A.~Bottino, and A.G.~Peeters, \textit{Nucl.~Fusion} \textbf{49}, 075010 (2009).

\bibitem{holland2002electromagnetic}
C.~Holland and P.H.~Diamond, \textit{Phys.~Plasmas} \textbf{9}, 3857 (2002).

\bibitem{horton1981toroidal}
W.~Horon, D.-I. Choi, and W.M.~Tang, \textit{Phys.~Fluids} \textbf{24}, 1077 (1981).

\bibitem{jitsuk2024multiscaleb}
T.~Jitsuk, ``Multi-scale interactions of tearing modes with microturbulence and ITG saturation-channel selection,''
\textit{Ph.D. thesis} (University of Wisconsin-Madison, 2024).

\bibitem{terry2018saturation}
P.W.~Terry, B.J.~Faber, C.C.~Hegna, V.V.~Mirnov, M.J.~Pueschel, and G.G.~Whelan, \textit{Phys.~Plasmas} \textbf{25}, 012308 (2018).

\end{thebibliography}
\end{document}